# When evidence modeling meets knowledge distillation: Towards reliable contrast-enhanced knowledge distillation for non-contrast medical image segmentation

Jianfeng Zhao [a], Shuo Li [b,c,*]

[a] *School of Biomedical Engineering, Western University, London, ON, Canada*
[b] *Department of Biomedical Engineering, Case Western Reserve University, Cleveland, OH 44106, USA*
[c] *Department of Computer and Data Sciences, Case Western Reserve University, Cleveland, OH 44106, USA*

## ARTICLE INFO

## ABSTRACT

Contrast-enhanced knowledge distillation promises to transform medical diagnostics and reveal promising approaches for tumor segmentation on non-contrast medical images. However, existing methods related to contrast-enhanced knowledge distillation still make it hard to distill reliable contrast-enhanced knowledge for tumor segmentation due to the limitations of (1) unable to quantify uncertainty information for reliable contrast-enhanced and non-contrast knowledge modeling, which leads to an over-confidence cross-domain adaptation for transferring contrast-enhanced knowledge; (2) using vision information only ignores rich semantic features in medical language, which make it hard to model complex tumor enhancement feature. In this study, we propose an evidence-guided and tumor-aware knowledge distillation (EGTA-KD) for transferring contrast-enhanced domain knowledge to non-contrast domain knowledge. Specifically, to achieve tumor-awareness by embedding semantic features from text, the tumor-aware cross-modal synchronizer (TACMS) is proposed to calculate tumor score maps for matching pixel wise image and text features. To achieve reliable cross-domain modeling for transferring contrast-enhanced knowledge, the innovative uncertainty-quantified evidence unit (UQEU) parameterizes the probability distribution within subjective logic to gather reliable evidence of contrast-enhanced knowledge while quantifying the uncertainty of prediction. Lastly, newly designed dual-level knowledge distillation (DLKD) minimizes tumor score map errors and matches evidence distribution for uncertainty-aware contrast-enhanced knowledge distillation. Extensive experiments of tumor segmentation on non-contrast medical images are performed using multi-modality medical image datasets (i.e., Brain MRI dataset, Liver MRI dataset, and Kidney CT dataset). Experimental results demonstrate the proposed EGTA-KD outperforms the other compared state-of-the-art methods, revealing its superiority of tumor segmentation on non-contrast medical images via uncertainty-aware contrast-enhanced knowledge distillation.

## 1. Introduction

Contrast-enhanced knowledge distillation involves transferring contrast-enhanced knowledge (i.e., knowledge extracted from contrast-enhanced medical images) to non-contrast medical images for tumor analysis. This approach promises to improve medical diagnosis and offers innovative methods for tumor analysis in non-contrast medical images (Savage, 2024; Hatsutani et al., 2023). However, existing medical image segmentation relies heavily on contrast-enhanced medical images, which inevitably brings shortcomings of contrast agent injection in clinical examination (Huynh et al., 2020). For instance, in MRI examinations, gadolinium-based contrast agents are widely used to enhance signal differences between normal and pathological tissues in brain, liver, and kidney imaging (Kinno and Sutter, 2023); while in CT, iodinated contrast media are commonly administered to improve vascular and tissue visualization, aiding in accurate lesion detection and characterization (Zopfs et al., 2021). Contrast-enhanced imaging is a standard tool in clinical practice for tumor segmentation and diagnosis (Wang et al., 2024; Stollmayer et al., 2025). By enhancing the visibility of tumor boundaries, contrast agents provide critical information that aids in accurate segmentation, treatment planning, and surgical evaluation (Zhao et al., 2020). This makes contrast-enhanced imaging particularly valuable in detecting tumors or delineating tumor boundaries. However, contrast-agent injection is associated with time-consuming, increased health risks, and higher costs, which limit its applicability in routine clinical practice (Zhao et al., 2021). The use of contrast agents leads to allergic reactions and renal complications, particularly for patients with impaired kidney function (Marckmann et al., 2006). Non-contrast imaging offers a safer alternative suitable for patients contraindicated for contrast agents. Despite its advantages in safety and accessibility, non-contrast imaging often lacks the contrast required for precise segmentation. Therefore, to provide a time-saving, safe, and inexpensive tool for clinical diagnosis and treatment, AI contrast agent generation has received increasing attention (Savage, 2024; Zhao et al., 2020).

* Corresponding author.
*E-mail address:* shuo.li11@case.edu (S. Li).

Contrast-enhanced knowledge distillation remains challenging due to the complex pixel enhancement and extra noise caused by contrast-agent injection (Wang et al., 2022b). Specifically, contrast agents often introduce heterogeneous intensity patterns across tumor and surrounding tissues, influenced by vascular dynamics and imaging timing, which complicate consistent feature representation (Bône et al., 2022). In addition, the enhancement process may introduce redundant or misleading signals, leading to variability and potential misalignment during knowledge transfer to non-contrast images (Bône et al., 2022). As shown in Fig. 1(A), the complex enhancement introduced by contrast-agent injection can easily lead to ambiguous tumor representation during feature extraction. Extra noise can easily lead to overconfident decision-making. These drawbacks complicate the use of AI-generated contrast-enhanced knowledge for tumor processing in non-contrast medical images. This limitation is particularly critical for surgical planning, tumor surveillance, and care in resource-limited settings, where non-contrast imaging provides a safer or more accessible alternative. Zhao et al. (2021) As shown in Fig. 1(B), although several studies have attempted to transfer contrast-enhanced knowledge to guide non-contrast medical image processing (Hatsutani et al., 2023; Liang et al., 2021; Xiao et al., 2019), these works are still limited, with no attempt to explore uncertainty-aware contrast-enhanced knowledge. Additionally, existing studies related to contrast agent generation relying solely on visual information overlook the rich semantic features present in medical language. For instance, the work of Zhang et al. (2021) explored contrast-enhanced knowledge transfer using an uncertainty-sifting self-ensembling method. However, their work only considers image information, ignoring complementary textual data, and their uncertainty modeling is limited to entropy-based pseudo-label filtering, lacking explicit and interpretable uncertainty quantification.

Evidencing modeling and cross-modal learning are expected to overcome the challenges of overconfident decision-making and complex pixel enhancement. On the one hand, thanks to the rich semantic information in text (Radford et al., 2021), the rise of cross-modal learning opens up huge opportunities for learning rich semantic knowledge from text features to understand complex medical images (Shrestha et al., 2023; Zhao et al., 2023). On the other hand, improving the reliability (e.g., robustness to distribution shifts and incorporating uncertainty estimation to decision-making) of medical image processing has gained great progress for accurately learning from medical image data across different domains, ensuring reliable tumor analysis (Gao et al., 2023; Zhao and Li, 2023). Inspired by these studies, this research aims to enhance tumor representation for complex pixel enhancement modeling by utilizing cross-modal learning and improve the confidence of pixel representation by evidence modeling for reliable knowledge distillation, as illustrated in Fig. 1(C). Specifically, in cross-modal learning, the common text features of contrast-enhanced and non-contrast images exhibit domain consistency. Embedding the semantic features extracted from the common text enhances domain consistency between the two modalities of medical images. Meanwhile, evidence modeling enables confident pixel representation by quantifying the uncertainty of predictions. Finally, distilling the evidence from the contrast-enhanced domain to guide the non-contrast domain provides a uncertainty-aware AI-driven contrast-enhanced knowledge transfer.

Contrast-enhanced knowledge distillation still has many limitations when using the existing cross-modal learning and knowledge distillation. Current cross-modal learning approaches like vision language models (VLM) are constrained to image-level image–text matching (Radford et al., 2021), which results in a loss of spatial information and lacks pixel-aware text feature embedding. Additionally, knowledge distillation methods rely on the logits obtained by $softmax$ function, which leads to over-confidence and compromises the reliability of contrast-enhanced knowledge learning (Han et al., 2022). For instance, many medical VLM-based works have been attempted for tasks such as classification (Lin et al., 2023a; You et al., 2023), detection (Liu et al., 2023), and segmentation (Liu et al., 2023; Aleem et al., 2024). However, directly transferring existing VLMs, such as contrastive language-image pre-training (CLIP (Radford et al., 2021)), for medical image segmentation still faces limitations. The algorithm for image–text matching in existing VLMs is usually deployed on the global average image features, embedding text features at the image level through multiplication (Radford et al., 2021) or fusion modules (Liu et al., 2023; Lüddecke and Ecker, 2022). This use of global average features results in a loss of spatial information, which is crucial for representing complex medical images, and introduces a gap in the pixel-prediction task such as tumor segmentation. For knowledge transfer via knowledge distillation (Gou et al., 2021), existing studies on medical image processing (Gao et al., 2019; Zhai et al., 2023) mainly focus on deploying knowledge distillation for various clinical applications. However, all these works ignore considering the reliability (i.e., incorporating uncertainty estimation to decision-making) of cross-domain knowledge learning during the transfer of cross-domain knowledge.

In this study, we proposed an **E**vidence-**G**uided and **T**umor-**A**ware **K**nowledge **D**istillation (EGTA-KD) for tumor segmentation on non-contrast medical images using reliable AI contrast-agent. Specifically, to achieve tumor-aware cross-modal learning by embedding semantic features from text, context-aware prompt learning is first introduced to capture contextual information in medical text. Then, as shown in Fig. 1(D), the tumor-aware cross-modal synchronizer (TACMS) is proposed to calculate tumor score maps for matching pixel wise image and text features. To achieve uncertainty-aware AI contrast-agent distillation for transferring contrast-enhanced knowledge, the innovative uncertainty-quantified evidence unit (UQEU) parameterizes the probability distribution within subjective logic to gather reliable evidence of contrast-enhanced knowledge while quantifying the uncertainty of prediction. Lastly, newly designed dual-level knowledge distillation (DLKD) achieves reliable AI contrast agent generation via distilling cross-modal contrast-enhanced knowledge on feature (i.e., tumor score maps) and response (i.e., evidence) levels. Our proposed EGTA-KD requires paired contrast-enhanced and non-contrast medical images, annotated with tumor segmentation labels, to facilitate cross-domain knowledge transfer. The datasets used for validation, such as the BraTS 2021 brain MRI dataset (1251 subjects), Liver MRI dataset (238 subjects), and Kidney CT dataset (113 subjects) are detailed in Section 4.1. The contributions of this work are summarized as follows:

- For the first time, a novel evidence-guided knowledge distillation framework, EGTA-KD, is proposed to model the evidence of contrast-enhanced knowledge for distillation, providing a reliable tool for tumor segmentation on non-contrast medical images.
- The proposed UQEU employed Dirichlet distribution and Demp ster–Shafer theory to parameterize the probability distribution within subjective logic. It quantifies the uncertainty information for uncertainty-aware contrast-enhanced knowledge modeling.
- The innovative TACMS leverages tailored matrix operations to calculate pixel wise tumor score maps for tumor-aware cross-modal learning, which bridges the gap between text and image fusion in medical image analysis.
- The DLKD minimizes tumor score map errors and matches evidence distribution using Kullback–Leibler divergence, ensuring that uncertainty-quantified probabilities from the non-contrast

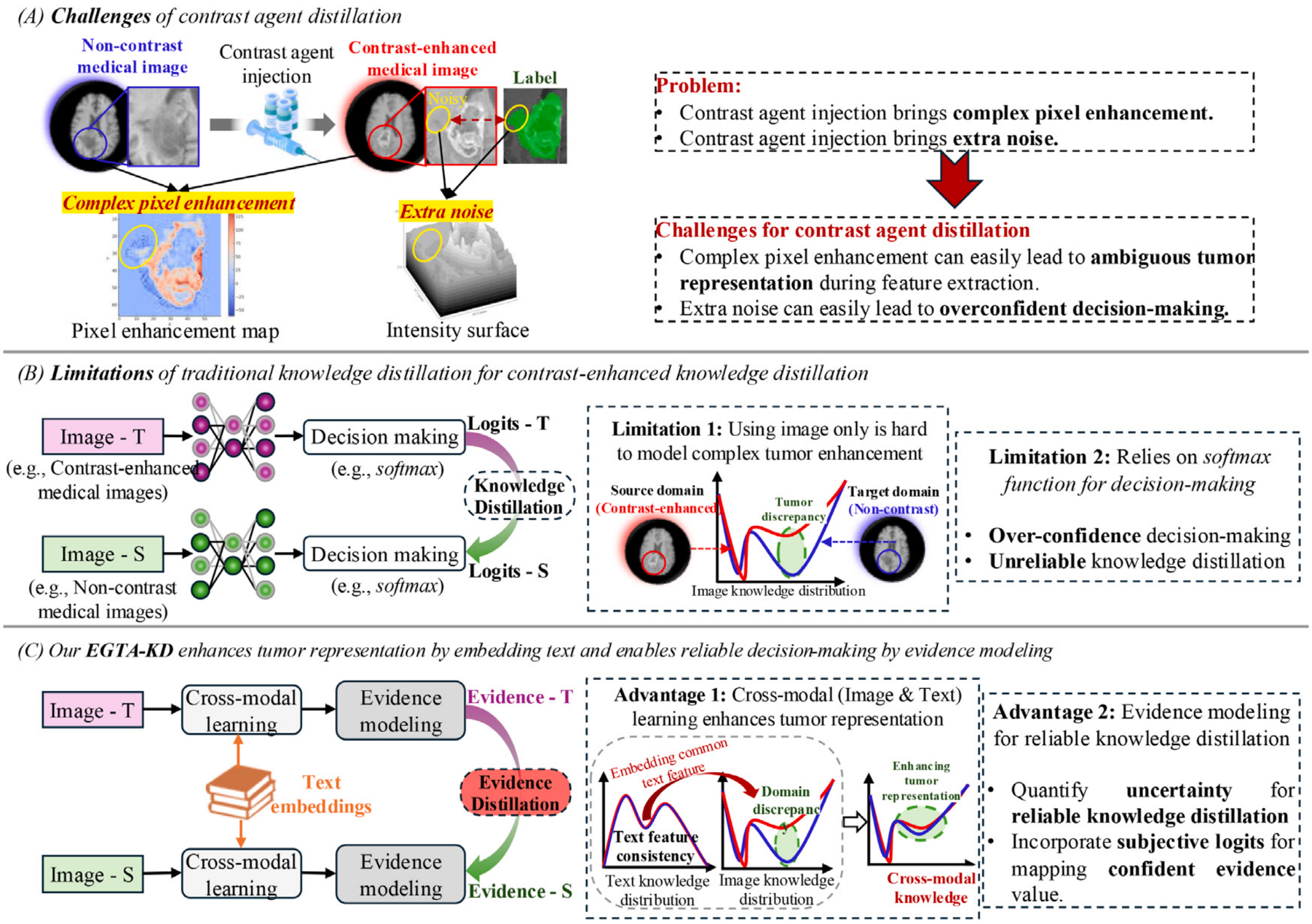

**Fig. 1.** Overview of the significance of reliable contrast-enhanced knowledge distillation. (A) Challenges of contrast-enhanced knowledge distillation, (B) Limitations of existing knowledge distillation framework for contrast-enhanced knowledge distillation, and (C) Advantages of our proposed EGTA-KD.

domain align with those from the contrast-enhanced domain for reliable contrast agent distillation.

## 2. Related work

### *2.1. Uncertainty-quantified evidence modeling for reliable knowledge transfer*

Uncertainty quantification via evidence theory plays a vital role in reliable medical image processing (Lambert et al., 2024), which gains increasing attention in various medical tasks (Gao et al., 2023; Zhao and Li, 2023). Evidence theory, also known as Dempster–Shafer theory (DST (Shafer, 1976)), is a powerful tool for modeling multi-domain information, integrating evidence, and making decisions by quantifying uncertain information. Driven by the success of evidence theory, researchers have sought to integrate it into machine learning (Alizadehsani et al., 2021). The work (Denoeux, 2000) pioneered this approach by proposing the first evidence neural network classifier. In medical image analysis, several studies have employed evidence fusion for processing multi-modality medical images (Lian et al., 2018; Gao et al., 2023). However, these efforts have primarily focused on using the DST combination rule for multi-source medical image fusion, without exploring the potential benefits of evidence distillation in cross-domain learning. Benefiting from the uncertainty-aware decision-making properties of evidence theory, transferring evidence from the contrast-enhanced domain to guide the non-contrast domain holds significant value in providing reliable AI contrast agent distillation.

While various uncertainty modeling approaches have been proposed for semi-supervised segmentation tasks, including ensemble-based methods (Yu et al., 2019; Peiris et al., 2023) and Monte Carlo dropout techniques (Wang et al., 2022a), these methods often face limitations in handling conflicting or incomplete evidence, particularly in cross-domain scenarios. The evidential fully convolutional network (Tong et al., 2021) employs Dempster–Shafer theory for single-modal tasks but relies on static mass function computation, limiting its adaptability in noisy or ambiguous conditions. Similarly, teacher-student frameworks like TraCoCo (Liu et al., 2024) and the triple-uncertainty guided mean teacher model (Wang et al., 2022d) focus on single-modality tasks, lacking explicit uncertainty modeling or cross-domain applicability. The work of Adiga Vasudeva et al. (2022) attempt uncertainty-aware frameworks but remain constrained to single-modal segmentation, without addressing feature alignment between contrast-enhanced and non-contrast images. Motivated by these studies, we utilize Dempster–Shafer theory combined with Dirichlet distributions to quantify and model uncertainty in cross-domain knowledge distillation. This approach leverages the strengths of evidence theory to transfer knowledge from the contrast-enhanced domain to the non-contrast domain, addressing modality-specific gaps and ensuring uncertainty-aware contrast agent distillation.

### *2.2. AI contrast agent generation for non-contrast medical image processing*

No work has attempted to integrate multi-modal (i.e., image and text) information for tumor segmentation on non-contrast medical images even though several works have attempted to segment tumors on non-contrast medical images to satisfy the clinical requirement of avoiding contrast agent injection. For instance, Xiao et al. (2019) provided a radiomics-guided generative adversarial network (GAN) for liver tumor segmentation without contrast agents, which for the first time attempted to segment liver tumor on T2FS by embedding contrast-enhanced MRI information in the discriminator. The work (Zhao et al., 2020) attempted to synthesize contrast-enhanced MRI using a Tripartite-GAN for liver tumor detection. The work (Hatsutani et al., 2023) proposed a protuberance detection network for kidney tumor segmentation on non-contrast CT images. There are also some works that focus on non-contrast brain medical image segmentation or detection, such as on non-contrast brain CT images (Liang et al., 2021;

Tuladhar et al., 2020; Schmitt et al., 2022) and on non-contrast brain MRI images (Prabhu Das et al., 2022). However, all these works just utilized vision features extracted from non-contrast medical images, without considering the common language features corresponding to the paired non-contrast and contrast-enhanced medical images.

### *2.3. Medical VLM and VQA for multi-modal learning*

Multi-modal learning by modeling paired vision–language information shows promising ways for vision task (Zhang et al., 2024). Benefiting from the rich semantic information in text, developing medical VLMs has recently become a new trend for medical image processing (Shrestha et al., 2023). For instance, benefit from the public release of large chest X-ray datasets and corresponding medical reports, many works have been devoted to the classification task in chest X-rays with embedding text knowledge (Huang et al., 2021; Liao et al., 2021; Müller et al., 2022; Seibold et al., 2022). In recent years, inspired by the success of CLIP (Radford et al., 2021), a few works attempted to deploy CLIP in medical imaging (Eslami et al., 2023; Wang et al., 2022c). Such as the work (Liu et al., 2023) proposed a fundamental medical CLIP-driven model for organ segmentation and tumor detection. The work (Li et al., 2023) proposed a model of language meets vision transformer for text-augmented medical image segmentation. Besides, for the first time, the work (Poudel et al., 2023) explored transfer learning in medical VLM by transferring natural image–text to the medical domain. Although there are many works trying to design medical VLMs for cross-modal learning, no work explored knowledge distillation guided VLMs for non-contrast medical image segmentation. Moreover, existing CLIP-like medical VLMs ignore the contextual information in medical text (Zhou et al., 2022b) and lack of ability to bridge the gap between image–text level CLIP embedding and pixel prediction tasks. Thus, these research gaps motivated us to develop context-aware prompt learning and tumor score maps to improve VLM-based medical image segmentation.

In addition to the discussed works, visual question answering (VQA) models, as highlighted in recent studies (Lin et al., 2023b; Vu et al., 2020), offer an alternative approach by reasoning about spatial relationships within images to answer localized, query-specific questions. These models are particularly effective in tasks such as object detection and region-based analysis, where spatial attention is critical. However, their primary focus on question-centric reasoning often relies on structured datasets with specific annotations, which limits their applicability to global feature alignment tasks. In contrast, our framework focuses on pixel-level alignment between contrast-enhanced and non-contrast images to enable reliable cross-modal knowledge transfer. This distinction allows our approach to address challenges in uncertainty quantification and pixel-wise feature alignment, which are beyond the typical scope of VQA models.

### *2.4. Knowledge distillation for medical image processing*

Knowledge distillation, a teacher-student network training method, has been widely used in the field of medical image processing. The work (Hinton et al., 2015) for the first time proposed the logit-based knowledge distillation strategy to distill the well-trained teacher knowledge to the target student network. Another respective knowledge distillation work (Adriana et al., 2015) indicated features also can be used as knowledge to guide the learning of student networks. Since then, knowledge distillation has achieved a series of successes in the fields of computer vision (Gou et al., 2021) and medical image processing (Li et al., 2020; Qin et al., 2021; Wang et al., 2023). For instance, the work (Dou et al., 2020) utilized knowledge distillation to distill semantic knowledge from high-level CNN representations for anatomical structures segmentation. The work (Gao et al., 2019) proposed a privileged modality distillation framework for vessel border detection. Besides, there are also some works attempted to deploy knowledge distillation for tumor segmentation (Hu et al., 2020; Lachinov et al., 2019; Zhai et al., 2023). However, these works ignores to parse the uncertainty of cross-domain knowledge for reliable knowledge distillation.

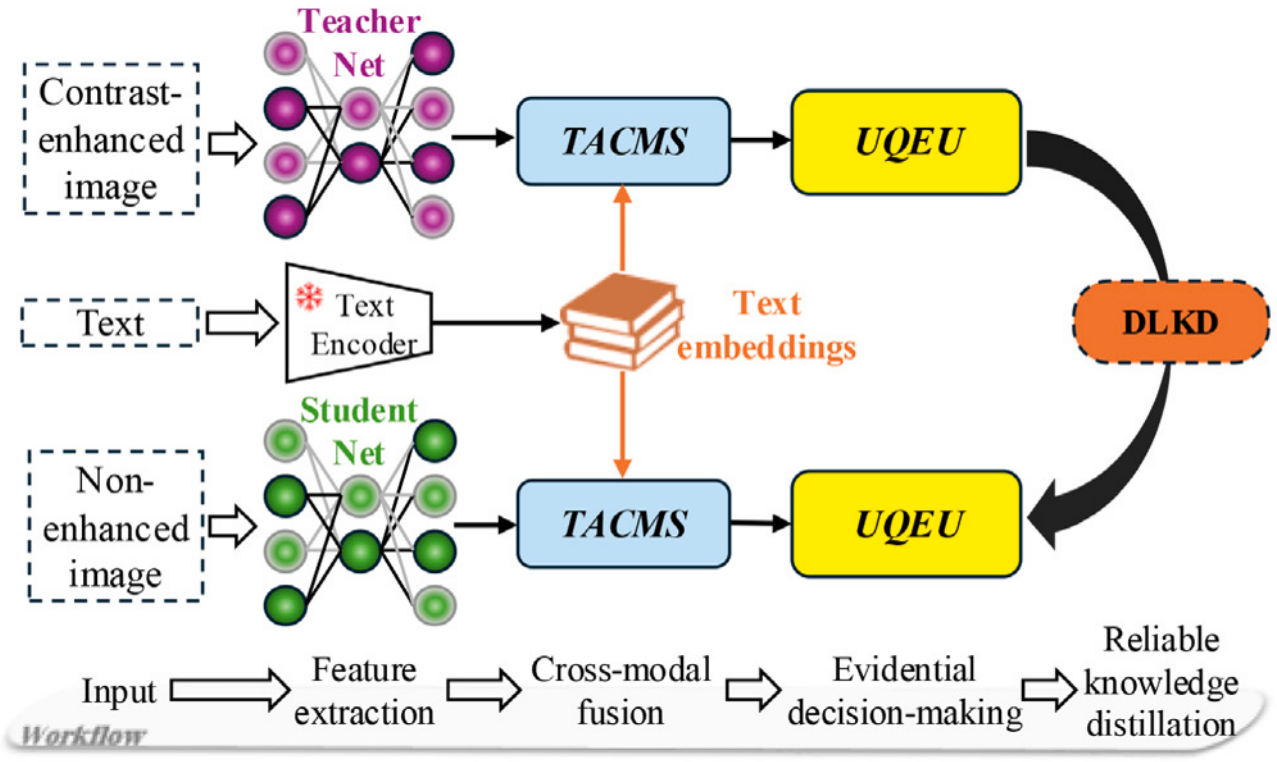

**Fig. 2.** The simplified workflow of EGTA-KD presents the relationship between Teacher-Net, Student-Net, and the core modules (TACMS, UQEU, and DLKD).

## 3. Method

### *3.1. Overview*

EGTA-KD is a comprehensive framework designed for reliable contrast-enhanced knowledge distillation. It transfers domain knowledge from contrast-enhanced to non-contrast medical images using evidence modeling to address predictive uncertainty. This approach incorporates cross-modal interaction mechanisms and employs Dirichlet distributions to represent evidence, facilitating effective knowledge distillation while quantifying uncertainty for improved segmentation. Fig. 2 illustrates the overall workflow of the proposed EGTA-KD framework, showcasing its key modules (tumor-aware cross-modal synchronizer (TACMS), uncertainty-quantified evidence unit (UQEU), and dual-level knowledge distillation (DLKD)) and their interactions:

- ***TACMS*** *for tumor-aware cross-modal learning*: TACMS is a cross-modal (vision–language) fusion module designed for pixel-level alignment of image and text features. It calculates tumor score maps by fusing spatial features from medical images with contextual information from text prompts, enabling tumor-aware feature integration. By leveraging text embeddings through context-aware prompt learning, TACMS facilitates segmentation tasks by embedding text information at the pixel level.
- ***UQEU*** *for reliable evidence modeling while quantifying uncertainty*: UQEU serves as the decision-making layer in EGTA-KD, quantifying uncertainty in pixel-level segmentation tasks. By utilizing Dirichlet distributions to model evidence and Dempster–Shafer theory to assign belief masses, UQEU enables precise quantification of prediction uncertainty. This approach allows the framework to capture both the confidence in accurate predictions and the ambiguity in uncertain regions, enhancing the ability to model non-contrast and contrast-enhanced knowledge.
- ***DLKD*** *for contrast-enhanced knowledge transfer*: DLKD is a novel knowledge distillation strategy designed to transfer knowledge from the teacher network (contrast-enhanced images) to the student network (non-contrast images) by aligning representations at both the feature level and output level. It minimizes tumor score map discrepancies and matches evidence distributions using Kullback–Leibler divergence, ensuring reliable knowledge transfer through spatial and evidence-level alignment between contrast-enhanced and non-contrast domains.

By utilizing these three modules, the EGTA-KD is performed via the following three stages:

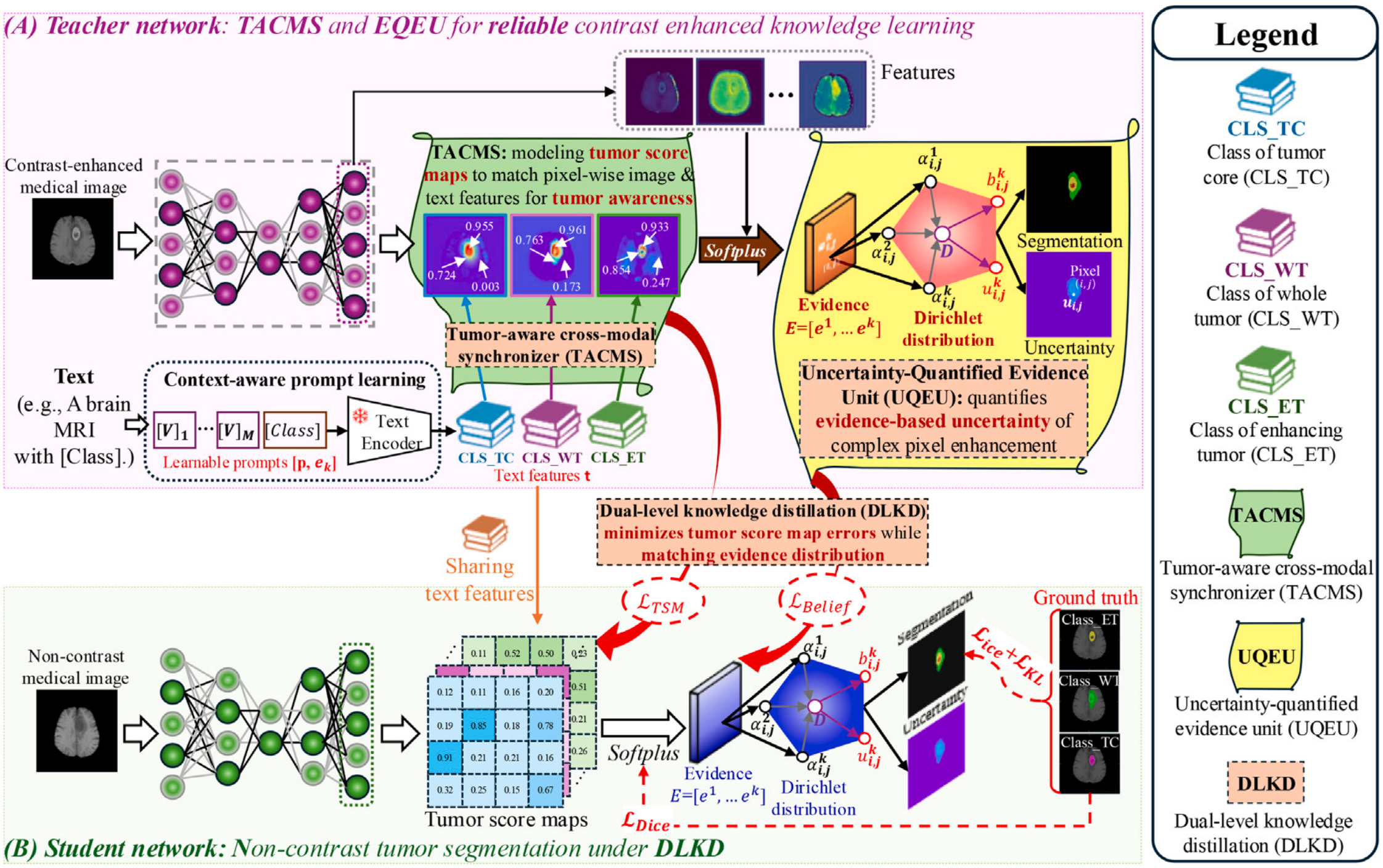

**Fig. 3.** Overview of our proposed EGTA-KD. It mainly contains three innovative parts for reliable contrast-enhanced knowledge distillation: TACMS for tumor-aware cross-modal learning, UQEU for reliable contrast-enhanced knowledge modeling with uncertainty quantification, and DLKD for reliable contrast agent distillation at both tumor score map and evidence level.

- *Pretraining teacher network (T-Net) with TACMS and UQEU*: The T-Net is fed with contrast-enhanced medical images $\mathcal{X}_{CE} \in \mathbb{R}^{h \times w \times N}$ and learnable medical prompt $[\mathbf{p}, \mathbf{e}_k]$, where $h, w, N$ are the height, width, and number of the input medical images. Next, after extracting vision features and encoding learnable prompts, TACMS is proposed to calculate tumor score maps via fusing image features $\mathbf{x}_{ce}^{f} \in \mathbb{R}^{H \times W \times C}$ and prompt features $\mathbf{t} \in \mathbb{R}^{K \times C}$, where $H, W, C$ are the height, width, and channel number of feature maps. Then, the yielded tumor score maps and feature maps are concatenated for evidence modeling. After the operation of $softplus$, the evidence modeling by UQEU mainly contains two layers: the evidence layer and the Dirichlet distribution layer for final segmentation and uncertainty estimation. Finally, under supervised learning using ground truth and optimization via back-propagation, the T-Net is trained to learn the uncertainty-aware knowledge in the contrast-enhanced domain.
- *S-Net training with DLKD*: The S-Net is first fed with non-contrast medical images $\mathcal{X}_{NC} \in \mathbb{R}^{h \times w \times N}$ for image features extraction. Next, similar to the procedure in T-Net, proposed TACMS and UQEU are employed for further feature processing and decision-making. Where TACMS calculates tumor score maps by feeding image features of $\mathbf{x}_{nc}^{f} \in \mathbb{R}^{H \times W \times C}$ and pre-stored prompt features $\mathbf{t}$ from T-Net. Finally, in addition to the supervision of ground truth, the T-Net is trained by the contrast-enhanced knowledge distillation from DLKD, where DLKD minimizes tumor score map errors and matches evidence distribution within the contrast-enhanced domain and non-contrast domain.
- *S-Net inference*: S-Net inference is performed by using the well-trained S-Net and pre-stored prompt features for the non-contrast domain knowledge learning, inputting non-contrast medical images and pre-stored prompt features, and outputting tumor segmentation results with uncertainty estimation. This process achieves evidence-guided and tumor-aware vision–language learning for tumor segmentation on non-contrast medical images, providing a contrast agent-free tool to assist clinical diagnosis.

## 3.2. TACMS calculates tumor score maps for tumor-aware cross-modal learning

The TACMS is a cross-modal (i.e., vision–language) fusion module, which converts the vision–language matching problem to a pixel level. It enhances pixel wise image–text feature fusion and makes full use of spatial information on medical images for the pixel-prediction task of tumor segmentation. The TACMS is fed with image features and text features for tumor score map calculation. As shown in Fig. 3(A), before tumor score maps calculation, we introduced context-aware prompt learning for text feature extraction, which enables capturing the contextual information in medical prompts. Thus, in this section, we give detailed templated-based text data, context-aware prompt learning, and tumor score map calculation for describing the mechanism of TACMS.

### 3.2.1. Template-based text data for prompt learning

To enhance tumor segmentation accuracy via cross-modal learning, template-based text prompts were employed to simulate clinical contexts for extracting contextual information. These templates represent a progression from highly structured to minimally structured textual descriptions, designed to evaluate the impact of text prompts on segmentation tasks. Table 1 illustrates three template versions designed for this study, each evaluating the impact of different text prompt structures on segmentation performance:

- Template v1: Provides detailed clinical context, simulating highly structured textual descriptions.
- Template v2: Uses conversationally structured prompts, offering segmentation class information through explicit and less formal phrasing.
- Template v3: Represents minimal textual descriptions, designed to assess the model performance with limited contextual information.

[CLS] in template-based text data represents segmentation classes (e.g., tumor core, whole tumor, enhancing tumor). By employing these

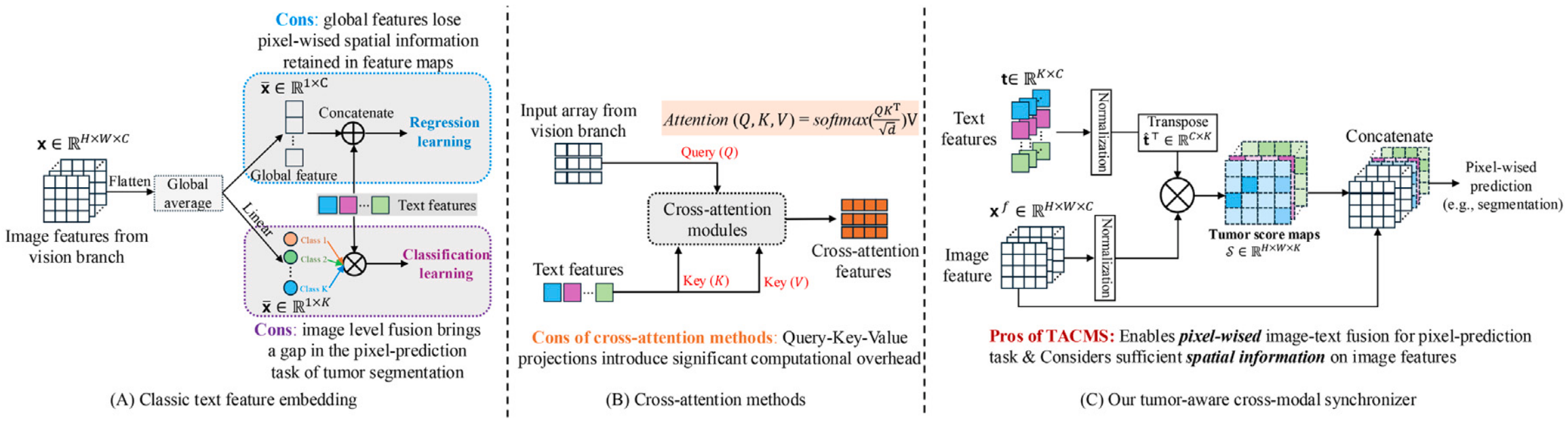

**Fig. 4.** Algorithm comparison: classic text feature embedding, cross-attention, and proposed TACMS. (A) Classic text feature embedding performs global image-level fusion or direct concatenation, which loses spatial information critical for segmentation. (B) Cross-attention mechanisms align features through query–key–value projections but introduce significant computational overhead. (C) The proposed TACMS generates tumor score maps, preserving rich spatial details and enabling pixel-level text embedding tailored for medical image segmentation tasks.

text templates, the framework integrates domain-specific language while reducing variability in textual descriptions. This approach is designed to align textual prompts with the spatial characteristics of medical images, thereby facilitating effective cross-modal learning for medical image segmentation (Liu et al., 2023).

### *3.2.2. Capturing contextual text information by context-aware prompt learning*

Studies have indicated that capturing contextual text information improves text encoding and the choice of medical text template is crucial for medical image segmentation (Zhou et al., 2022a; Liu et al., 2023). Following the study of context optimization (Zhou et al., 2022b), context-aware prompt learning is introduced to convert medical text to learnable prompts for capturing contextual information and exploring the robustness of diverse medical text templates. As the text branch shown in Fig. 3(A), after feeding medical text (e.g., `A brain MRI with a [CLS]`), context-aware prompt learning first convert the medical text to a learnable prompt vector $[\mathbf{p}, \mathbf{e}_k]$:

$$[\mathbf{p}, \mathbf{e}_k] = [V]_1, [V]_2, \ldots, [V]_M[CLS_k], \quad 1 \leq k \leq K \tag{1}$$

where $\mathbf{p} \in \mathbb{R}^{M \times E}$ represents the learnable textual contexts $\{[V]_1, [V]_2, \ldots, [V]_M\}$, which are shared across all classes, and $\mathbf{e}_k \in \mathbb{R}^E$ is the embedded $k$th [class] name. Each $[V]_M$ is defined as a 512-dimensional (i.e., embedding dimension $E$ is equal to 512) word embedding (i.e., the same as CLIP (Radford et al., 2021)) and $M$ represents the number of context tokens. For instance, the structured templates in the Table 1 (e.g., `A brain MRI with a [CLS]`) are directly mapped to the learnable prompt vector $[\mathbf{p}, \mathbf{e}_k]$ in Eq. (1), where $\mathbf{p}$ is the learnable contexts $\{[V]_1, [V]_2, \ldots, [V]_M\}$ corresponding to the fixed contextual part (e.g., "`A brain MRI with a`") and $\mathbf{e}_k$ is the embedded vector of the segmentation class (e.g., whole tumor, tumor core, or enhancing tumor). Similar text prompt mapping strategies for different templates are illustrated in Zhou et al. (2022b), which our implementation follows.

Feeding the learnable prompt vectors $[\mathbf{p}, \mathbf{e}_k]$ into pre-trained text encoder from CLIP (Radford et al., 2021), context-aware prompt learning can yield the text features $\mathbf{t} \in \mathbb{R}^{K \times C}$. In this situation, the text features $\mathbf{t}$ contain both contextual information from the medical template and the class embedding knowledge. These text features can be optimized via back-propagation during the pre-training stage through the supervised loss function $\mathcal{L}_{Sup}$ from the teacher network. The prompt learning is integrated as part of the entire segmentation framework rather than optimized independently. Specifically, the ground truth used in the first stage consists of pixel-wise segmentation masks. These pixel-level annotations provide essential supervision for training the teacher network. No text-wise annotations are directly used as ground truth; instead, textual information is incorporated into the tumor score map and indirectly optimized via supervised learning.

**Table 1**
Template-based textual data for cross-modal learning.

| | |
| --- | --- |
| Template v1 | A brain MRI with tumor, including [CLS_1], [CLS_2], and [CLS_3] regions; A liver MRI with [CLS]; A kidney CT scan with [CLS]. |
| Template v2 | There are [CLS_1], [CLS_2], and [CLS_3] regions in the brain MRI;<br>There is a [tumor] in the Liver MRI;<br>There is a [tumor] in the kidney CT scan. |
| Template v3 | An image of [CLS]. |

After the pre-training stage, the well-trained text features $\mathbf{t}$ are pre-stored as optimized embeddings for use in the student network. During student training, these features are directly utilized to maintain alignment between textual and visual embeddings, preserving consistency with the teacher network's learned representations. At inference time, they are retrieved and combined with visual features to guide segmentation without requiring prompt re-encoding.

### *3.2.3. Tumor score map incorporates rich spatial information of medical images and enables pixel-level text embedding for segmentation tasks*

Our proposed tumor score map achieves pixel wise text embedding and provides a bridge for DLKD to distill cross-modal (i.e., text and image) knowledge on the feature level. As shown in Fig. 4(A), in the classic method for text feature embedding (Liu et al., 2023; Lüddecke and Ecker, 2022), they usually directly concatenate text features and image features. This image–text level feature fusion has a substantial gap in embedding text features for the pixel-prediction task of tumor segmentation. Cross-attention methods (in Fig. 4(B)) compute attention weights for every token in one modality (e.g., text) against every token in another modality (e.g., image). This typically involves key–query–value projections and large-scale attention maps, leading to complex computation (Jaegle et al., 2021). To enhance image–text feature fusion for the pixel-prediction task of tumor segmentation, the proposed TACMS (in Fig. 4(C)) utilizes a series of operations of normalization, matrix transpose, multiplication, and concatenation to embed text feature on the pixel level. Specifically, each text vector is divided by its L2 norm, and each pixel-level visual feature $\mathbf{x}^f_{i,j}$ is independently divided by its own L2 norm across the feature channels. After performing normalization on paired vision–text features, tumor score maps $\mathcal{S}$ are proposed to integrate medical image features $\mathbf{x}^f$ and text features $\mathbf{t}$.

$$\mathcal{S} = \hat{\mathbf{x}}^f \hat{\mathbf{t}}^{\mathsf{T}}, \quad \mathcal{S} \in \mathbb{R}^{H \times W \times K} \tag{2}$$

where $\hat{\mathbf{x}}^f$ and $\hat{\mathbf{t}}$ represent the normalization of $\mathbf{x}^f$ and $\mathbf{t}$ along the channel dimension. In this situation, tumor score maps $\mathcal{S}$ bridge paired image–text features for tumor segmentation in a pixel wise vision-text matching strategy. Lastly, tumor score maps are concatenated to image features for evidence modeling and dual-level knowledge distillation.

### 3.3. UQEU parameterize the probability distribution within subjective logic for evidence modeling and uncertainty estimation

The proposed UQEU is a decision-making module designed based on the framework of subjective logic (Jsang, 2018), establishing Dirichlet distribution as the belief distribution in DST (Shafer, 1976). In this study, UQEU is proposed to replace the traditional $softmax$ layer for reliable evidence modeling and uncertainty estimation. First, the evidence value $e_{i,j}^k$ is computed by concatenating the tumor score maps and vision features from the segmentation U-Net, followed by a $softplus$ activation. It is then used to calculate the Dirichlet distribution parameters within UQEU. These parameters link evidence values to belief mass and uncertainty mass, as defined under the DST (Shafer, 1976). This enables interpretable predictions by explicitly modeling the uncertainty and confidence in class probabilities. After obtaining evidence value $e_{i,j}^k$, UQEU mainly contains two steps of using evidence values to calculate Dirichlet distribution parameters and uncertainty is obtained by calculating belief mass and uncertainty mass. The Dirichlet distribution parameters are calculated as follows:

$$\alpha_{i,j}^k = e_{i,j}^k + 1 \tag{3}$$

where $k$ is the class index and $(i, j)$ represents the pixel coordinates of the medical image. $\alpha_{k_{i,j}}$ are the parameters of the Dirichlet distribution, ensuring they are positive and suitable for the Dirichlet distribution (Jsang, 2018). Next, the belief mass $b_{i,j}^k$ and uncertainty mass $u_{i,j}^k$ are derived from the Dirichlet distribution parameters. Belief mass indicates the confidence in a particular class, while uncertainty mass represents the uncertainty. Accordingly, assuming the total number of classes is $K$, the sum of the Dirichlet parameters $D$ is:

$$D = \sum_{k=1}^{K} \alpha_{i,j}^k = \sum_{k=1}^{K} (e_{i,j}^k + 1) \tag{4}$$

where belief mass $b_{i,j}^k$ and uncertainty mass $u_{i,j}^k$ are defined as:

$$b_{i,j}^k = \frac{e_{i,j}^k}{D} = \frac{\alpha_{i,j}^k - 1}{D}, \qquad u_{i,j} = \frac{K}{D} \tag{5}$$

The belief map has a spatial dimension of $H \times W \times K$, where each value indicates the model's belief in class $k$ at pixel $(i, j)$. In contrast, the uncertainty map is of dimension $H \times W$, with each value representing the total uncertainty across all classes at pixel $(i, j)$, derived from the Dirichlet parameters. These two outputs together provide spatially resolved segmentation confidence and uncertainty estimation. These formulas ensure that the sum of belief mass $b_{i,j}^k$ and uncertainty mass $u_{i,j}$ is 1:

$$\sum_{k=1}^{K} b_{i,j}^k + u_{i,j} = 1 \tag{6}$$

The outputs of UQEU are the predicted probability map $\mathcal{P}_{i,j}^k$ and the uncertainty map $u_{i,j}$. The predicted probability $\mathcal{P}_{i,j}^k = \frac{\alpha_{i,j}^k}{D}$ takes into account both the evidence and the normalization factor $D$, which includes the total evidence and inherent uncertainty. On the contrary, the uncertainty $u_{i,j}$ reflects the lack of confidence in assigning pixel $(i, j)$ to any specific class. Higher $u_{i,j}$ indicates greater ambiguity, while lower $u_{i,j}$ signals stronger confidence in the predictions. Benefiting from the evidence-based uncertainty quantification of contrast-enhanced domain knowledge, UQEU enables reliable contrast-enhanced knowledge transfer via evidence distillation.

### 3.4. DLKD minimizes tumor score map errors and matches evidence distribution for contrast-enhanced knowledge transfer

DLKD is a strategy that distills knowledge from cross-modal learning in the contrast-enhanced domain to the non-contrast domain. Compared to classic cross-modal knowledge distillation for cross-modal learning (like CLIP-KD (Yang et al., 2023)), the EGTA-KD newly designs dual level distillation of tumor score map and evidence. Besides, we propose to reuse the common text features corresponding to the paired contrast-enhanced medical images and non-contrast medical images, which facilitates knowledge distillation and reduces the computation. The architecture of our DLKD as shown in Fig. 5, the knowledge distillation is achieved by minimizing tumor score map errors and matching evidence distribution. Specifically, for tumor score map distillation via minimizing tumor score map errors, mean square error (MSE) (Chen et al., 2021b; Gou et al., 2021) are utilized as distillation loss $\mathcal{L}_{TSM}$:

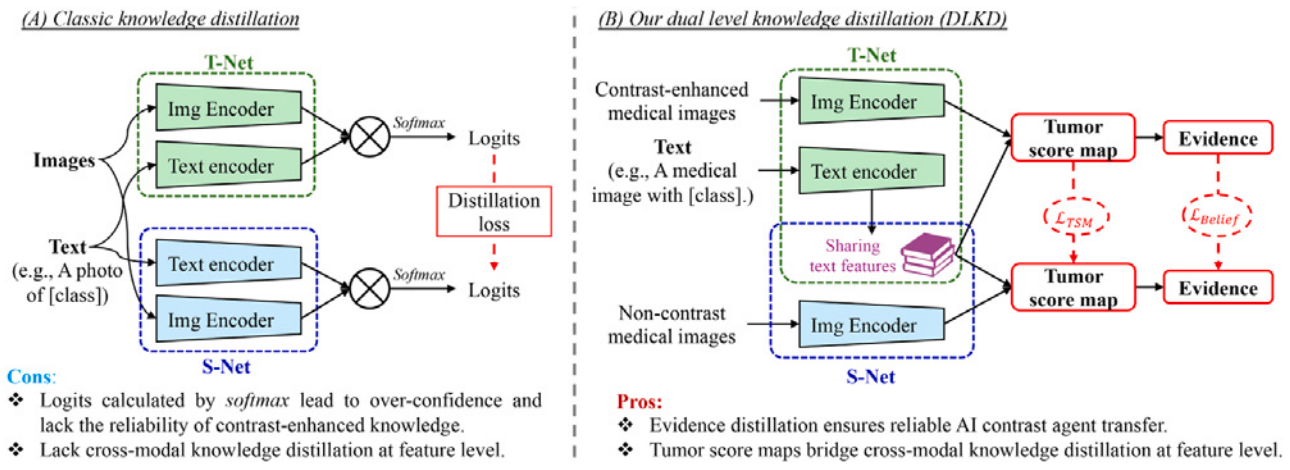

**Fig. 5.** Algorithm comparison between classic knowledge distillation in vision language model and our DLKD. (A) The knowledge distillation in the classic method is performed between independent T-Net and S-Net on the response level. (B) Our DLKD concerns the feature level distillation using tumor score map and the response level distillation using evidence. Moreover, to further improve distillation and reduce computation, we reuse the common text features corresponding to the paired contrast-enhanced medical images and non-contrast medical images.

$$\mathcal{L}_{TSM}(\mathcal{S}^T, \mathcal{S}^S) = MSE(\mathcal{S}^T, \mathcal{S}^S) \tag{7}$$

where $\mathcal{S}^T$ and $\mathcal{S}^S$ denote the tumor score map yielded by T-Net and S-Net respectively. For evidence distillation loss $\mathcal{L}_{Belief}$, Kullback–Leibler (KL) divergence is employed to match the output distribution of T-Net and S-Net, which originally proposed by work (Hinton et al., 2015):

$$\mathcal{L}_{Belief}(\mathcal{P}^T, \mathcal{P}^S, \tau) = \tau^2 KL(\mathcal{P}^T/\tau, \mathcal{P}^S/\tau) \tag{8}$$

where $\mathcal{P}^T$ and $\mathcal{P}^S$ denote the uncertainty-aware probability predicted by T-Net and S-Net respectively, $\tau$ is the temperature used for controlling the importance of soft target (Hinton et al., 2015). In this situation, the DLKD bridges cross-modal knowledge distillation at feature level via loss $\mathcal{L}_{TSM}$ and ensures reliable contrast-enhance knowledge transfer via loss $\mathcal{L}_{Belief}$.

### 3.5. Optimization and inference

The EGTA-KD is optimized by supervised loss $\mathcal{L}_{Sup}$ and distillation loss of $\mathcal{L}_{TSM}$ and $\mathcal{L}_{Belief}$, where $\mathcal{L}_{Sup}$ consists of three components as follows:

$$\mathcal{L}_{Sup} = \mathcal{L}_{ice} + \mathcal{L}_{KL} + \mathcal{L}_{Dice} \tag{9}$$

The $\mathcal{L}_{ice}$ is an improved cross-entropy loss, which is designed to optimize the EGTA-KD while taking into account the evidence collected from the data, ensuring that the uncertainty is properly estimated. The $\mathcal{L}_{ice}$ derived by considering the relationship between the Dirichlet distribution parameters and the traditional cross-entropy loss, which can be defined as (Sensoy et al., 2018):

$$\mathcal{L}_{ice} = \sum_{n=1}^{C} y_m^k \left( \psi(S_m) - \psi(\alpha_m^k) \right) \tag{10}$$

where $y_m^k$ is the ground truth label for the $k$th class of the $m$th sample, $\psi(\cdot)$ is the digamma function, $S_m$ is the sum of the Dirichlet distribution parameters for the $m$th sample. The KL divergence loss $\mathcal{L}_{KL}$ in the context of evidential deep learning measures the divergence between the predicted Dirichlet distribution and a prior distribution. This helps in regularizing our EGTA-KD by ensuring that the evidence collected aligns well with the expected distribution, thus managing uncertainty more effectively. According to work the Sensoy et al. (2018), $\mathcal{L}_{KL}$ is defined as follow:

$$\mathcal{L}_{KL} = \log\left(\frac{\Gamma\left(\sum_{k=1}^{K}\widetilde{\alpha}_m^k\right)}{\Gamma(K)\prod_{k=1}^{K}\Gamma(\widetilde{\alpha}_m^k)}\right) + \sum_{k=1}^{K}(\widetilde{\alpha}_m^k - 1)\left(\psi(\widetilde{\alpha}_m^k) - \psi\left(\sum_{k=1}^{K}\widetilde{\alpha}_m^k\right)\right) \tag{11}$$

where $\Gamma(\cdot)$ is the gamma function, $\widetilde{\alpha}_m^k = y_m^k + (1 - y_m^k) \odot \alpha_m^k$ represents the filtered Dirichlet parameters. Lastly, since the tumor score maps can be viewed as preliminary segmentation results, the soft Dice loss $\mathcal{L}_{Dice}$ is utilized as auxiliary loss for optimizing segmentation network. It can be defined as:

$$\mathcal{L}_{Dice} = \frac{2y_m^k p_m^k + \epsilon}{y_m^k + p_m^k + \epsilon} \tag{12}$$

where $\epsilon$ is a small constant added for numerical stability, $p_m^k$ is the predicted probability using $softmax(\mathcal{S})$ layer before evidence modeling of the $m$th sample for class $k$. Therefore, the tumor score map, resulting from cross-modal fusion, can serve as a preliminary segmentation result for network optimization. The T-Net is trained by supervised loss $\mathcal{L}_{Sup}$. S-Net is trained by the combination of supervised loss $\mathcal{L}_{Sup}$ and distillation loss of $\mathcal{L}_{TSM}$ and $\mathcal{L}_{Belief}$.

In our framework, the contributions of the different losses are balanced by setting their weights equally to 1. Specifically, the supervised loss $\mathcal{L}_{Sup}$ integrates cross-entropy loss $\mathcal{L}_{ice}$, KL divergence loss $\mathcal{L}_{KL}$, and Dice loss $\mathcal{L}_{Dice}$, ensuring robust optimization of segmentation tasks. Additionally, the distillation losses, namely tumor score map loss $\mathcal{L}_{TSM}$ and evidence-based belief matching loss $\mathcal{L}_{Belief}$, are equally weighted. This uniform weighting simplifies the optimization process and ensures that each component contributes effectively to the overall learning objective.

We show the Algorithm 1 summarized the procedure of EGTA-KD. The algorithm mainly contains three parts: pre-training of T-Net, S-Net training with knowledge distillation, and S-Net inference. The T-Net pre-training mainly contains six stages forward propagation and the stage of parameter update. The S-Net training mainly goes through six stages forward propagation and the stage of parameter update. The S-Net inference mainly consists of two stages.

## 4. Experiments

### *4.1. Dataset*

The proposed EGTA-KD is validated on a brain MRI dataset (i.e., BraTS 2021[1] (Baid et al., 2021; Menze et al., 2014)), a liver MRI dataset, and a kidney CT dataset.

- **BraTS 2021 dataset** consists of 1251 subjects with 4 aligned MRI modalities: non-contrast medical images (i.e., T1, T2, and Flair) and contrast-enhanced T1 (T1ce). The segmentation labels consist of GD-enhancing tumor (ET), necrotic tumor core (NCR), and peritumoral edematous (ED), which are combined into 3 nested subregions: Enhancing Tumor (ET) region, Tumor Core (TC) region (i.e. ET+NCR), and Whole Tumor (WT) region (i.e. ET+ED+NCR). The resolution of the brain MRI is $240 \times 240$.
- **Liver MRI dataset** comprises 238 subjects, including 110 with hemangioma and 128 with hepatocellular carcinoma (HCC). Each subject has three aligned MRI modalities: non-contrast medical images (namely, T1 and T2), and T1ce (obtained with a gadobutrol 0.1 mmol/kg protocol on a 3T MRI scanner). The segmentation labels for hemangiomas and HCC were provided by two radiologists with over 8 years of experience. In cases of differing interpretations, the two experts must reach an agreement. The resolution of each liver MRI image is $256 \times 256$.

[1] http://braintumorsegmentation.org/.

**Algorithm 1:** Procedure of EGTA-KD

**Input:** Contrast-enhanced medical images $\mathcal{X}_{CE}$; Non-contrast medical images $\mathcal{X}_{NC}$; Medical text $\mathcal{X}_t$; Ground truth label $y$; Temperature parameter $\tau$; Batchsize $n$; Learning rate $\eta^T$ and $\eta^S$, Iteration number $M$<br>
**Output:** Learned parameters $\{\Psi^T, \Psi^S\}$<br>
*Pretraining of T-Net*<br>
**begin**<br>
1) Initialize parameters $\Psi^T$<br>
**for** *step in* $M$ **do**<br>
**begin**<br>
2) Get semantic features $\mathbf{x}_{ce}^f$ from vision branch;<br>
Get text features $\mathbf{t}$ from text branch;<br>
3) Get tumor score map by $\mathcal{S}^T = \hat{\mathbf{x}}_{ce}^f \hat{\mathbf{t}}^\top$;<br>
4) Get preliminary probability $p^T$ by $softmax$ layer;<br>
5) Get evidence value $e^T$ by $softplus$ layer;<br>
6) Get Dirichlet parameter $b^T$,$D^T$, uncertainty-aware probability $\mathcal{P}^T$, and uncertainty $u^T$by UQEU;<br>
**end**<br>
**begin**<br>
7) Update $\Psi^T$: $\Psi^T = \Psi^T - \eta^T \nabla \mathcal{L}_{Sup}(y, p^T, e^T, D^T)$;<br>
**end**<br>
**end**<br>
8) Get optimized parameters $\Psi^T$ and well-trained knowledge $\{\mathcal{S}^T, B^T, \mathbf{t}\ \}$<br>
**end**<br>
*Training process of S-Net*<br>
**begin**<br>
1) Initialize parameters $\Psi^S$<br>
**for** *step in* $M$ **do**<br>
**begin**<br>
2) Get semantic features $\mathbf{x}_{nc}^f$ from vision branch;<br>
3) Get tumor score map by $\mathcal{S}^S = \hat{\mathbf{x}}_{nc}^f \hat{\mathbf{t}}^\top$;<br>
4) Get preliminary probability $p^S$ by $softmax$ layer;<br>
5) Get evidence value $e^S$ by $softplus$ layer;<br>
6) Get Dirichlet parameter $b^S$,$D^S$, uncertainty-aware probability $\mathcal{P}^S$, and uncertainty $u^S$by UQEU;<br>
**end**<br>
**begin**<br>
6) Update $\Psi^S$: $\Psi^S = \Psi^S - \eta^S \nabla(\mathcal{L}_{Sup}(y, p^S, e^S, D^S) + \mathcal{L}_{TSM}(\mathcal{S}^T, \mathcal{S}^S) + \mathcal{L}_{Belief}(\mathcal{P}^T, \mathcal{P}^S))$;<br>
**end**<br>
**end**<br>
7) Get optimized parameters $\Psi^S$<br>
**end**<br>
*S-Net inference*<br>
**Stage1:**Fed non-contrast medical images and text into well-trained S-Net.<br>
**Stage2:**Tumor segmentation and uncertainty estimation through forward propagate with trained weights.

- **Kidney CT dataset** contains 113 subjects with kidney tumor. Each subject has the corresponding non-contrast CT images and contrast-enhanced CT images. The kidney tumor segmentation labels were performed by a radiologist with more than 10 years of experience. The resolution of the kidney CT scan is $256 \times 256$.

### *4.2. Implementation details*

The training and testing of EGTA-KD is performed on a 5-fold cross-validation. In EGTA-KD, the vision branch adopted U-Net (Ronneberger et al., 2015) as the image encoder and decoder for image feature extraction. The text branch adopted a pre-trained text encoder in CLIP (Radford et al., 2021) for fine-tuning and prompt feature extraction. For the learning rate, the initial value of $\eta^T$ in the T-Net and $\eta^S$ in the S-Net start with $1 \times 10^{-3}$ and $1 \times 10^{-4}$ respectively, end with $1 \times 10^{-5}$ based on the decay coefficient of 0.8. Batch size $n$ equals 2 and iteration number $M$ equals $10^5$ (for Liver MRI dataset and Kidney CT dataset) and $10^6$ (for BraTS 2021 dataset), respectively. Pretraining the teacher network takes approximately 13 h for the BraTS 2021 dataset, 4.5 h for the Liver MRI, and 3 h for the Kidney CT datasets. Training the student network requires around 8 h for the BraTS 2021 dataset, 3.5 h for the Liver MRI, and 2.5 h for the Kidney CT datasets. Inference is conducted only with the student network, which takes approximately 0.3 s per 2D slice. The Temperature parameter $\tau$ in the knowledge distillation is the default set to 1. The channel number of the first convolutional layer in S-Net's vision branch equals the number of non-contrast modalities (i.e., 3 for the brain MRI dataset, 2 for the liver MRI dataset, and 1 for the kidney CT dataset). All experimental procedures are deployed on two Nvidia RTX 3090Ti graphics cards. The pseudo-code of EGTA-KD is shown in Algorithm 1.

### 4.3. Evaluation metrics

The dice similarity coefficient (DSC) quantitatively measures segmentation performance by comparing the similarity between the predicted segmentation $\hat{\mathcal{Y}}_P$ and the ground truth $\mathcal{Y}$. It is defined as follows:

$$DSC = \frac{2|\mathcal{Y} \cap \hat{\mathcal{Y}}_P|}{|\mathcal{Y}| + |\hat{\mathcal{Y}}_P|} \times 100\% \tag{13}$$

The Hausdorff Distance (HD) evaluates the shape similarity between two regions by measuring the distance between their boundaries. It can be defined as:

$$\begin{aligned} &HD(\hat{\mathcal{Y}}_{Pe}, \mathcal{Y}_e) = \\ &max\left( \max_{\hat{y}_{Pe} \in \hat{\mathcal{Y}}_{Pe}} ( \min_{y_e \in \mathcal{Y}_e} d(\hat{y}_{Pe}, y_e)), \max_{y_e \in \mathcal{Y}_e} ( \min_{\hat{y}_{Pe} \in \hat{\mathcal{Y}}_{Pe}} d(y_e, \hat{y}_{Pe})) \right) \end{aligned} \tag{14}$$

where $\hat{\mathcal{Y}}_{Pe}$ and $\mathcal{Y}_e$ denote the edge points set of the $\hat{\mathcal{Y}}_P$ and $\mathcal{Y}$, respectively. To increase the robustness of the Hausdorff Distance (HD) index and reduce the impact of outliers, a common approach called HD95 excludes the top 5% of point-to-point distances and uses the remaining 95% for calculation, resulting in a more stable index.

## 5. Results and analysis

The EGTA-KD is validated in the brain, liver, and kidney tumor segmentation on non-contrast medical images. The visual segmentation results are shown in Fig. 6 and the quantitative analysis results of DSC and HD95 are shown in Tables 2 and 3, respectively. Experimental results indicate that EGTA-KD accurately segments tumors, which achieves an average DSC value of 0.908 for brain tumor segmentation, an average DSC value of 0.905 for liver tumor segmentation, and a DSC value of 0.763 for kidney tumor segmentation. For HD95 evaluation criteria, EGTA-KD achieves an average HD95 value of 6.23 mm for brain tumor segmentation, an average HD95 value of 3.52 mm for liver tumor segmentation, and an HD95 value of 3.05 mm for kidney tumor segmentation.

### 5.1. Performance comparison

The EGTA-KD has been validated by comparing with approaches including a baseline model nnU-Net (Isensee et al., 2021), a GAN-based non-contrast medical image segmentation method namely radiomics-guided GAN (Rg-GAN (Xiao et al., 2019)), a state-of-the-art (SoTA) approach CLIP-driven universal model (CLIP-UniMo (Liu et al., 2023)) for medical image segmentation, and two knowledge distillation approaches that knowledge distillation network (KD-Net (Hu et al., 2020)) and privileged knowledge learning (PKL (Chen et al., 2021a)) for multi-modality medical image segmentation.

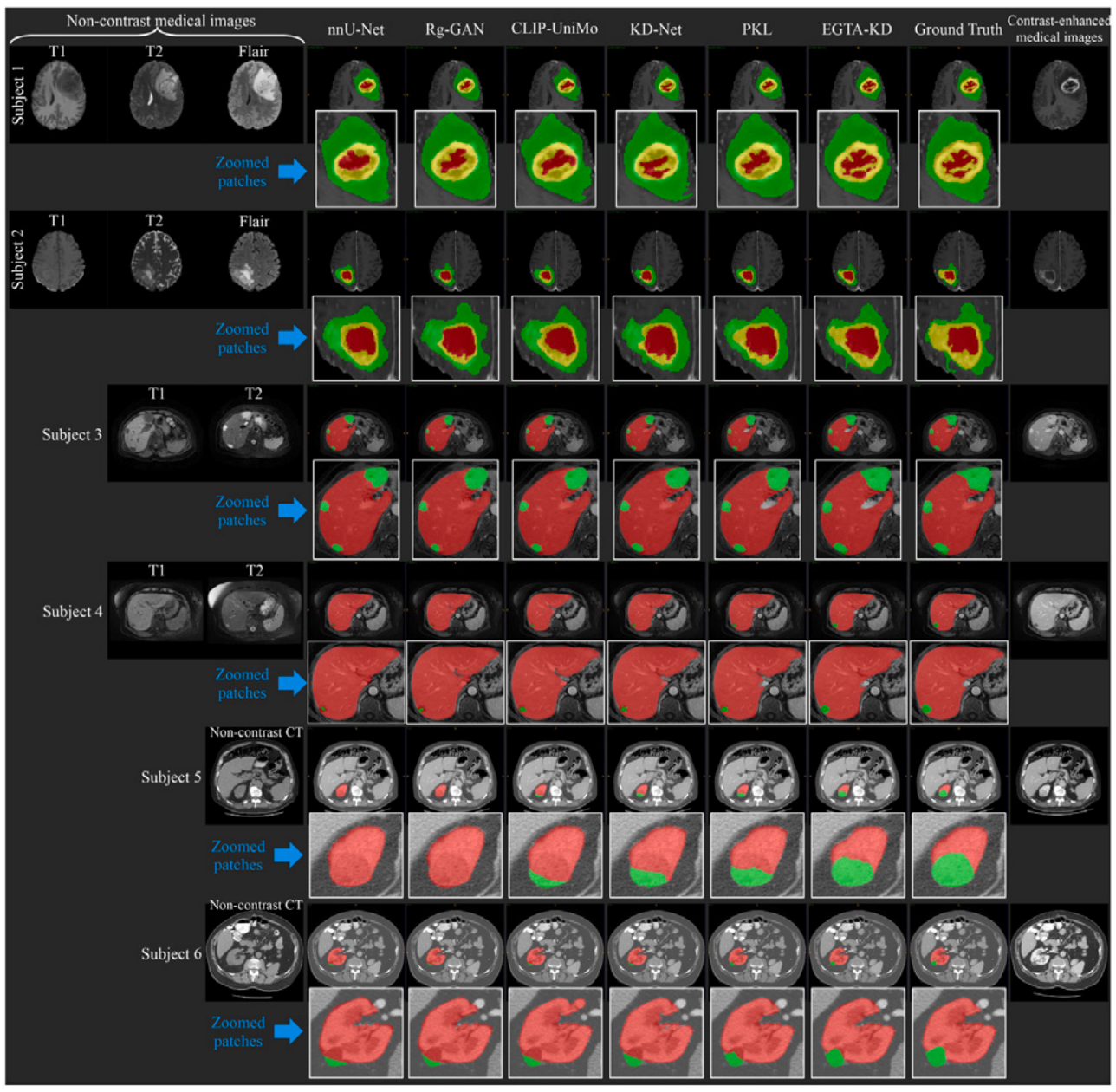

**Fig. 6.** The visual examples for tumor segmentation on non-contrast medical images. Subject 1 and subject 2 are brain tumor segmentation on multi-modality non-contrast medical images of T1, T2, and Flair. Subject 3 and subject 4 are liver tumor segmentation on non-contrast medical images of T1 and T2. Subject 5 and subject 6 are kidney tumor segmentation on non-contrast CT. Where the zoomed local patches are the brain tumor region, liver region, and kidney region on these three types of subjects. Our EGTA-KD gains the best overlap with ground truth among these compared methods.

*Setting of the competing sota methods:.*

- nnU-Net (Isensee et al., 2021) was trained on non-contrast medical images. The first channel number was set to equal the number of multi-modality non-contrast medical images. Each channel corresponds to one of the modalities in the input. Such as setting the first channel number equal to 3 for the brain MRI dataset, 2 for the liver MRI dataset, and 1 for the kidney CT dataset.
- Rg-GAN (Xiao et al., 2019) was trained using both non-contrast medical images (input to generator) and contrast-enhanced medical images (input to discriminator) and tested using non-contrast medical images (only remaining the generator for testing by removing the discriminator).
- CLIP-UniMo (Liu et al., 2023) was trained using non-contrast medical images and a fixed prompt medical template (i.e., `A MRI/CT of a [CLS].`, which is the best choice of medical template in CLIP-UniMo).
- KD-Net (Hu et al., 2020) was trained by using both contrast-enhanced medical images (input for T-Net training) and non-contrast medical images (input for S-Net training). The testing of KD-Net only used non-contrast medical images for inference via the well-trained S-Net.
- PKL (Chen et al., 2021a) was trained by using both contrast-enhanced medical images (input for T-Net training) and non-contrast medical images (input for S-Net training). Defining contrast-enhance medical images as the privileged modality to guide non-contrast medical image segmentation. The testing of PKL only used non-contrast medical images for inference via the well-trained S-Net.

Extensive experiments indicated that our EGTA-KD outperforms the competing methods for non-contrast medical image segmentation. The compared segmentation results and quantitative evaluations (DSC and HD95) are presented in Fig. 6, Tables 2 and 3, respectively.

**Table 2**
The quantitative evaluation of DSC with respect to tumor segmentation on non-contrast medical images and the paired t-test results between our EGTA-KD and other methods. The ± numbers represent the standard deviation calculated by 5-fold cross-validation. The p-values indicate statistical significance.

| | HD95 (mm) for Brain MRI | | | | HD95 (mm) for Liver MRI | | | HD95 (mm) for |
| --- | --- | --- | --- | --- | --- | --- | --- | --- |
| | WT | ET | TC | $Avg_{Brain}$ | Hemangioma | HCC | $Avg_{Liver}$ | Kidney tumor |
| Quantitative results | | | | | | | | |
| nnU-Net (Isensee et al., 2021) | 8.18 ±2.58 | 10.41 ±3.67 | 9.67 ±3.38 | 9.82 ±3.27 | 6.05 ±2.03 | 6.88 ±2.26 | 6.42 ±2.15 | 5.28 ±2.12 |
| Rg-GAN (Xiao et al., 2019) | 8.05 ±2.53 | 10.16 ±3.61 | 9.51 ±3.32 | 9.50 ±3.22 | 5.89 ±1.98 | 6.75 ±2.09 | 6.26 ±2.05 | 5.24 ±2.07 |
| CLIP-UniMo (Liu et al., 2023) | 7.67 ±2.33 | 9.80 ±3.38 | 8.76 ±3.24 | 8.82 ±3.02 | 5.26 ±1.87 | 6.62 ±1.95 | 5.94 ±1.89 | 4.96 ±1.98 |
| KD-Net (Hu et al., 2020) | 7.45 ±2.25 | 9.45 ±3.32 | 8.37 ±3.16 | 8.40 ±2.89 | 4.48 ±1.67 | 5.58 ±1.85 | 4.85 ±1.78 | 4.57 ±1.87 |
| PKL (Chen et al., 2021a) | 7.40 ±2.21 | 9.46 ±3.25 | 8.35 ±3.05 | 8.38 ±2.84 | 4.46 ±1.59 | 5.52 ±1.77 | 4.82 ±1.72 | 4.55 ±1.65 |
| **EGTA-KD** | **5.83 ±1.25** | **7.05 ±1.76** | **6.14 ±1.52** | **6.23 ±1.57** | **3.28 ±1.04** | **3.56 ±1.01** | **3.52 ±1.03** | **3.05 ±1.12** |
| P-value results | | | | | | | | |
| nnU-Net (Isensee et al., 2021) | <0.001 | <0.001 | <0.001 | <0.001 | <0.001 | <0.001 | <0.001 | <0.001 |
| Rg-GAN (Xiao et al., 2019) | <0.001 | <0.001 | <0.001 | <0.001 | <0.005 | <0.001 | <0.005 | <0.001 |
| CLIP-UniMo (Liu et al., 2023) | <0.001 | <0.001 | <0.001 | <0.001 | <0.005 | <0.005 | <0.005 | <0.001 |
| KD-Net (Hu et al., 2020) | <0.005 | <0.001 | <0.001 | <0.004 | <0.008 | <0.005 | <0.006 | <0.005 |
| PKL (Chen et al., 2021a) | <0.005 | <0.001 | <0.001 | <0.002 | <0.012 | <0.005 | <0.009 | <0.005 |

**Table 3**
The quantitative evaluation of HD95 with respect to tumor segmentation on non-contrast medical images and the paired t-test results between our EGTA-KD and other methods. The ± numbers represent the standard deviation calculated by 5-fold cross-validation. The p-values indicate statistical significance.

| | HD95 (mm) for Brain MRI | | | | HD95 (mm) for Liver MRI | | | HD95 (mm) for |
| --- | --- | --- | --- | --- | --- | --- | --- | --- |
| | WT | ET | TC | $Avg_{Brain}$ | Hemangioma | HCC | $Avg_{Liver}$ | Kidney tumor |
| Quantitative results | | | | | | | | |
| nnU-Net (Isensee et al., 2021) | 8.18 ±2.58 | 10.41 ±3.67 | 9.67 ±3.38 | 9.82 ±3.27 | 6.05 ±2.03 | 6.88 ±2.26 | 6.42 ±2.15 | 5.28 ±2.12 |
| Rg-GAN (Xiao et al., 2019) | 8.05 ±2.53 | 10.16 ±3.61 | 9.51 ±3.32 | 9.50 ±3.22 | 5.89 ±1.98 | 6.75 ±2.09 | 6.26 ±2.05 | 5.24 ±2.07 |
| CLIP-UniMo (Liu et al., 2023) | 7.67 ±2.33 | 9.80 ±3.38 | 8.76 ±3.24 | 8.82 ±3.02 | 5.26 ±1.87 | 6.62 ±1.95 | 5.94 ±1.89 | 4.96 ±1.98 |
| KD-Net (Hu et al., 2020) | 7.45 ±2.25 | 9.45 ±3.32 | 8.37 ±3.16 | 8.40 ±2.89 | 4.48 ±1.67 | 5.58 ±1.85 | 4.85 ±1.78 | 4.57 ±1.87 |
| PKL (Chen et al., 2021a) | 7.40 ±2.21 | 9.46 ±3.25 | 8.35 ±3.05 | 8.38 ±2.84 | 4.46 ±1.59 | 5.52 ±1.77 | 4.82 ±1.72 | 4.55 ±1.65 |
| **EGTA-KD** | **5.83 ±1.25** | **7.05 ±1.76** | **6.14 ±1.52** | **6.23 ±1.57** | **3.28 ±1.04** | **3.56 ±1.01** | **3.52 ±1.03** | **3.05 ±1.12** |
| P-value results | | | | | | | | |
| nnU-Net (Isensee et al., 2021) | <0.001 | <0.001 | <0.001 | <0.001 | <0.001 | <0.001 | <0.001 | <0.001 |
| Rg-GAN (Xiao et al., 2019) | <0.001 | <0.001 | <0.001 | <0.001 | <0.001 | <0.001 | <0.001 | <0.001 |
| CLIP-UniMo (Liu et al., 2023) | <0.001 | <0.001 | <0.001 | <0.001 | <0.005 | <0.004 | <0.005 | <0.003 |
| KD-Net (Hu et al., 2020) | <0.007 | <0.004 | <0.001 | <0.005 | <0.011 | <0.006 | <0.010 | <0.001 |
| PKL (Chen et al., 2021a) | <0.002 | <0.001 | <0.001 | <0.001 | <0.001 | <0.001 | <0.001 | <0.001 |

**Table 4**
The quantitative evaluation of DSC and the corresponding paired t-test results for the ablation studies in non-contrast medical image segmentation. The ± numbers represent the standard deviation calculated by 5-fold cross-validation. The p-values indicate the statistical significance of the ablation components.

| | DSC for Brain MRI | | | | DSC for Liver MRI | | | DSC for |
|---|---|---|---|---|---|---|---|---|
| | WT | ET | TC | $\text{Avg}_{Brain}$ | Hemangioma | HCC | $\text{Avg}_{Liver}$ | Kidney tumor |
| Ablation studies | | | | | | | | |
| *w/o* DLKD | 0.926 ±0.038 | 0.854 ±0.050 | 0.871 ±0.046 | 0.880 ±0.039 | 0.933 ±0.033 | 0.845 ±0.051 | 0.882 ±0.043 | 0.731 ±0.044 |
| *w/o* CAPL | 0.928 ±0.034 | 0.873 ±0.042 | 0.872 ±0.039 | 0.891 ±0.041 | 0.931 ±0.031 | 0.864 ±0.045 | 0.891 ±0.036 | 0.758 ±0.041 |
| *w/o* TACMS | 0.925 ±0.36 | 0.875 ±0.044 | 0.874 ±0.038 | 0.892 ±0.040 | 0.934 ±0.031 | 0.867 ±0.043 | 0.893 ±0.37 | 0.754 ±0.043 |
| *w/o* UQEU | 0.926 ±0.038 | 0.856 ±0.047 | 0.873 ±0.044 | 0.881 ±0.038 | 0.931 ±0.030 | 0.845 ±0.047 | 0.883 ±0.044 | 0.732 ±0.042 |
| *w/* MC-dropout | 0.925 ±0.034 | 0.856 ±0.049 | 0.871 ±0.041 | 0.881 ±0.036 | 0.933 ±0.031 | 0.846 ±0.047 | 0.885 ±0.040 | 0.733 ±0.039 |
| **EGTA-KD** | **0.937 ±0.032** | **0.890 ±0.035** | **0.894 ±0.037** | **0.908 ±0.035** | **0.943 ±0.028** | **0.874 ±0.034** | **0.905 ±0.031** | **0.763 ±0.039** |
| P-value results | | | | | | | | |
| *w/o* DLKD | <0.001 | <0.001 | <0.001 | <0.001 | <0.001 | <0.001 | <0.001 | <0.001 |
| *w/o* CAPL | <0.006 | <0.003 | <0.001 | <0.003 | <0.004 | <0.001 | <0.002 | <0.003 |
| *w/o* TACMS | <0.004 | <0.001 | <0.001 | <0.003 | <0.002 | <0.001 | <0.002 | <0.005 |
| *w/o* UQEU | <0.001 | <0.001 | <0.001 | <0.001 | <0.001 | <0.001 | <0.001 | <0.001 |
| *w/* MC-dropout | <0.001 | <0.001 | <0.001 | <0.001 | <0.001 | <0.001 | <0.001 | <0.001 |

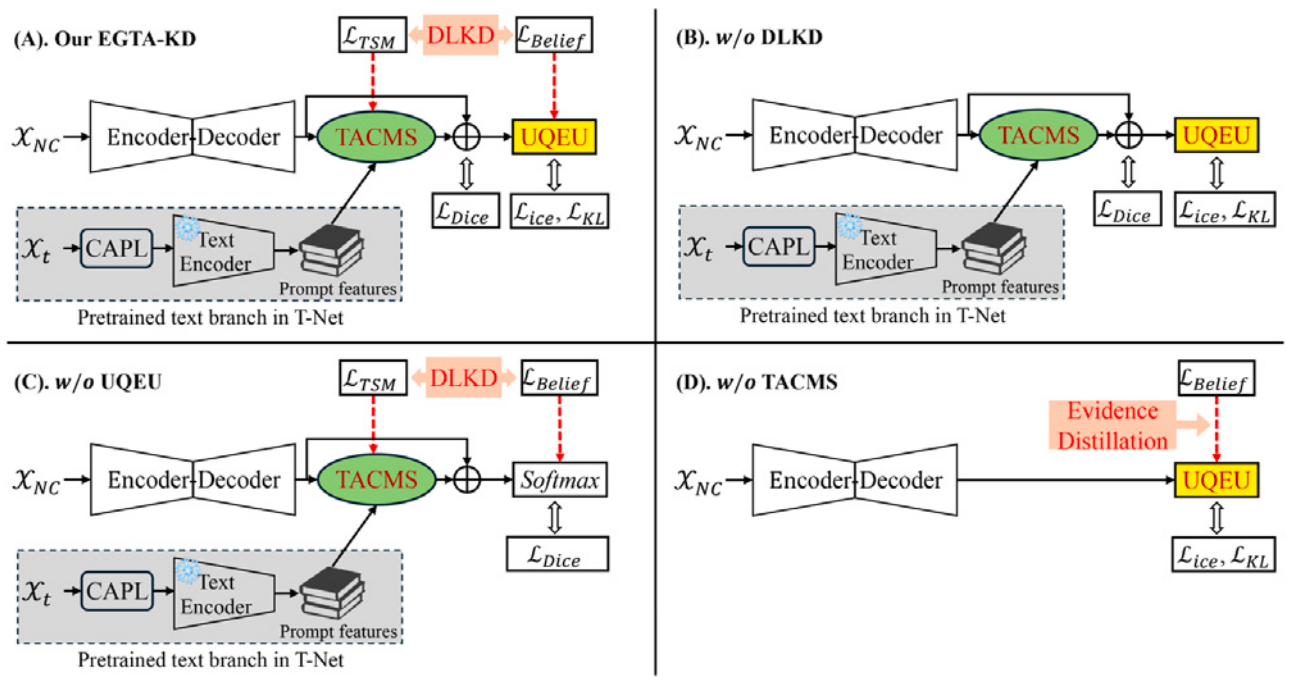

**Fig. 7.** Structures of the (A) our proposed EGTA-KD, (B) EGTA-KD without DLKD, (C) EGTA-KD without UQEU, and (D) EGTA-KD without TACMS.

We found that segmentation performance on the kidney dataset is relatively modest compared to the brain and liver datasets. This is primarily attributed to two factors. First, the kidney dataset contains only single-modality non-contrast CT images, which lack the richer semantic information present in the multi-modality MRI inputs of the other datasets. Second, kidney tumors are generally smaller, which makes them inherently more difficult to segment due to limited size and less distinguishable boundaries. These dataset-specific challenges contribute to the observed performance differences.

## 5.2. Ablation study

To verify the contributions of DLKD, UQEU, and TACMS. We performed the comparison among our EGTA-KD, the EGTA-KD without DLKD (*w/o* DLKD), the EGTA-KD without TACMS (*w/o* TACMS), and the EGTA-KD without UQEU (*w/o* UQEU). The quantitative analysis results of our ablation studies are shown in Tables 4 and 5, which demonstrated that these three parts of our EGTA-KD contribute to the tumor segmentation on non-contrast medical images.

### 5.2.1. Evaluation of DLKD

DLKD contributes to non-contrast medical image segmentation and enhances the confidence of tumor region feature representation by minimizing tumor score map errors and matching evidence distribution. To verify the contribution of DLKD, we removed the knowledge distillation of tumor score map and evidence in EGTA-KD. The structure of $w/o$ DLKD is shown in Fig. 7(B). In this case, EGTA-KD lost the constrain from $\mathcal{L}_{kd}$ and $\mathcal{L}_{TSM}$. The quantitative results are shown in the second row of Tables 4 and 5. The segmentation performance dropped when the knowledge distillation of tumor score map and evidence were removed. Specifically, the average DSC value for brain tumor segmentation ($\text{Avg}_{Brain}$) decreased by 2.8%, in which the segmentation performance of the ET region decreased the most by 3.6%. The average DSC value for liver tumor segmentation ($\text{Avg}_{Liver}$) decreased by 2.3%. The DSC value for kidney tumor segmentation decreased by 3.2%. The HD95 values of $\text{Avg}_{Brain}$, $\text{Avg}_{Liver}$, and kidney tumor increased by 1.97 mm, 1.07 mm, and 1.31 mm, respectively.

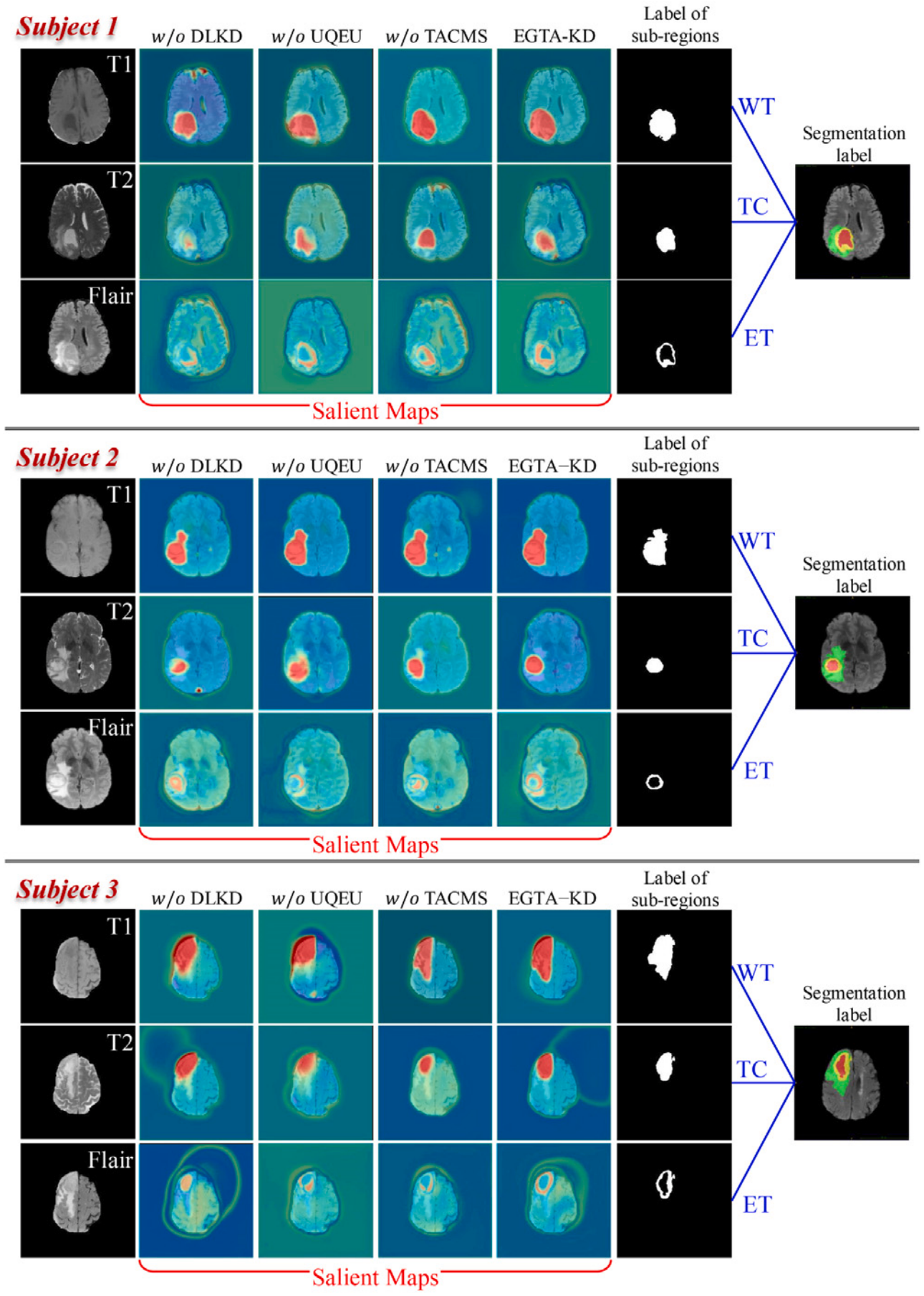

**Fig. 8.** Salient maps were obtained by our EGTA-KD and ablation study frameworks of *w/o* DLKD, *w/o* UQEU, and *w/o* TACMS. Salient maps provide intuitive visualization for evaluating the contribution of DLKD, UQEU, and TACMS. Meanwhile, it also provides a confidence evaluation of tumor segmentation.

**Table 5**
The quantitative evaluation of HD95 and the corresponding paired t-test results for the ablation studies in non-contrast medical image segmentation. The ± numbers represent the standard deviation calculated by 5-fold cross-validation. The p-values indicate the statistical significance of the ablation components.

| | HD95 (mm) for Brain MRI | | | | HD95 (mm) for Liver MRI | | | HD95 (mm) for |
| --- | --- | --- | --- | --- | --- | --- | --- | --- |
| | WT | ET | TC | $\text{Avg}_{Brain}$ | Hemangioma | HCC | $\text{Avg}_{Liver}$ | Kidney tumor |
| Ablation studies | | | | | | | | |
| $w/o$ DLKD | 6.36 ±1.71 | 9.21 ±2.96 | 7.36 ±2.32 | 8.20 ±2.54 | 3.85 ±1.54 | 5.58 ±1.73 | 4.59 ±1.64 | 4.36 ±1.61 |
| $w/o$ CAPL | 6.30 ±1.54 | 8.09 ±2.24 | 7.18 ±1.83 | 7.17 ±2.01 | 3.80 ±1.38 | 4.26 ±1.41 | 3.97 ±1.39 | 3.75 ±1.42 |
| $w/o$ TACMS | 6.28 ±1.57 | 8.21 ±2.24 | 7.05 ±1.76 | 7.13 ±1.93 | 3.75 ±1.34 | 4.42 ±1.36 | 4.03 ±1.35 | 3.97 ±1.61 |
| $w/o$ UQEU | 6.35 ±1.68 | 9.24 ±2.91 | 7.31 ±2.35 | 8.11 ±2.50 | 3.81 ±1.51 | 5.63 ±1.77 | 4.55 ±1.62 | 4.27 ±1.53 |
| $w/$ MC-dropout | 6.33 ±1.66 | 9.26 ±2.90 | 7.31 ±2.36 | 8.13 ±2.51 | 3.84 ±1.50 | 5.61 ±1.79 | 4.56 ±1.61 | 4.30 ±1.51 |
| **EGTA-KD** | **5.83 ±1.25** | **7.05 ±1.76** | **6.14 ±1.52** | **6.23 ±1.57** | **3.28 ±1.04** | **3.56 ±1.01** | **3.52 ±1.03** | **3.05 ±1.12** |
| P-value results | | | | | | | | |
| $w/o$ DLKD | <0.001 | <0.001 | <0.001 | <0.001 | <0.001 | <0.001 | <0.001 | <0.001 |
| $w/o$ CAPL | <0.003 | <0.002 | <0.001 | <0.002 | <0.002 | <0.001 | <0.001 | <0.001 |
| $w/o$ TACMS | <0.004 | <0.002 | <0.001 | <0.002 | <0.004 | <0.001 | <0.002 | <0.001 |
| $w/o$ UQEU | <0.001 | <0.001 | <0.001 | <0.001 | <0.001 | <0.001 | <0.001 | <0.001 |
| $w/$ MC-dropout | <0.001 | <0.001 | <0.001 | <0.001 | <0.001 | <0.001 | <0.001 | <0.001 |

Moreover, for brain tumor segmentation, experiments show that distilling the cross-modal knowledge of contrast-enhanced medical images and text benefits ET and TC region segmentation more than WT region segmentation. From the perspective of medical imaging, contrast-enhanced medical images provide clearer and more accurate information about ET and TC regions than non-contrast medical images (Baid et al., 2021; Ji et al., 2019). In order to provide a more intuitive visualization of the changes in the region of interest of the EGTA-KD, salient maps obtained by GradCAM (Selvaraju et al., 2017) are utilized to compare the activation for brain tumor sub-regions of attention. As shown in Fig. 8, compared with the $w/o$ DLKD framework, the salient map obtained by our EGTA-KD is more accurate concerning classes of ET and TC sub-regions. All these experimental results indicated that distilling the cross-modal knowledge from contrast-enhanced medical image–text benefits tumor segmentation on non-contrast medical images.

#### *5.2.2. Evaluation of TACMS*

TACMS contributes to non-contrast medical image segmentation by fusing paired image–text information at the pixel-level and enhances the confidence of tumor region feature representation. To verify the contribution of TACMS, we removed the TACMS in EGTA-KD for the ablation study. The structure of $w/o$ TACMS is shown in Fig. 7(D). When TACMS was removed, the EGTA-KD lost the text feature embedding and the tumor score map calculation. Meanwhile, $w/o$ TACMS also lost the constraints of the distillation loss $\mathcal{L}_{TSM}$ and soft Dice loss $\mathcal{L}_{Dice}$ based on the score map. The quantitative results are shown in the fourth row of Tables 4 and 5. Specifically, the DSC value of $\text{Avg}_{Brain}$ decreased by 1.6%, in which the DSC value of the TC region decreased the most by 2%. The average DSC value for $\text{Avg}_{Liver}$ decreased by 1.2%. The DSC value for kidney tumor segmentation decreased by 0.8%. The HD95 values of $\text{Avg}_{Brain}$, $\text{Avg}_{Liver}$, and kidney tumor increased by 0.9 mm, 0.51 mm, and 0.92 mm, respectively.

In order to further explore the impact of TACMS on tumor segmentation, salient maps shown in Fig. 8 provide a more intuitive visualization of the changes in the region of interest between EGTA-KD and $w/o$ TACMS. From the comparison of salient maps yielded by EGTA-KD and $w/o$ TACMS, salient maps obtained by EGTA-KD shows more accurate attention in terms of TC and ET region segmentation. It indicated that embedding text information by tumor score maps enhances the confidence of TC and ET region segmentation. All these results proved that TACMS contributes to tumor segmentation on non-contrast medical images.

#### *5.2.3. Evaluation of UQEU*

UQEU contributes to non-contrast medical image segmentation by modeling reliable medical image knowledge with uncertainty estimation. To verify the contribution of UQEU, we replaced the UQEU in EGTA-KD by $softmax$ layer for the ablation study. The structure of $w/o$ UQEU is shown in Fig. 7(C). When UQEU was removed, the EGTA-KD lost the constrain from improved cross-entropy loss $\mathcal{L}_{ice}$ and KL divergence loss $\mathcal{L}_{KL}$. And in the $w/o$ UQEU, the $\mathcal{L}_{Belief}$ will be calculated using the probability predicted by $softmax$ function. The quantitative results are shown in the Tables 4 and 5. Specifically, the DSC value of $\text{Avg}_{Brain}$ decreased by 2.7%, in which the DSC value of the ET region decreased the most by 3.4%. The average DSC value for $\text{Avg}_{Liver}$ decreased by 2.2%. The DSC value for kidney tumor segmentation decreased by 3.1%. The HD95 values of $\text{Avg}_{Brain}$, $\text{Avg}_{Liver}$, and kidney tumor increased by 1.88 mm, 1.03 mm, and 1.22 mm, respectively.

### *5.3. Comparison with uncertainty-based methods*

To further evaluate the superiority of UQEU for quantifying uncertainty information during tumor segmentation, we compared both the quantitative and qualitative uncertainty estimation results between our UQEU and MC-dropout (Gal and Ghahramani, 2016). Specifically, the compared method (named *w/* MC-dropout) introduced the MC-dropout layer to replace our UQEU for uncertainty estimation.

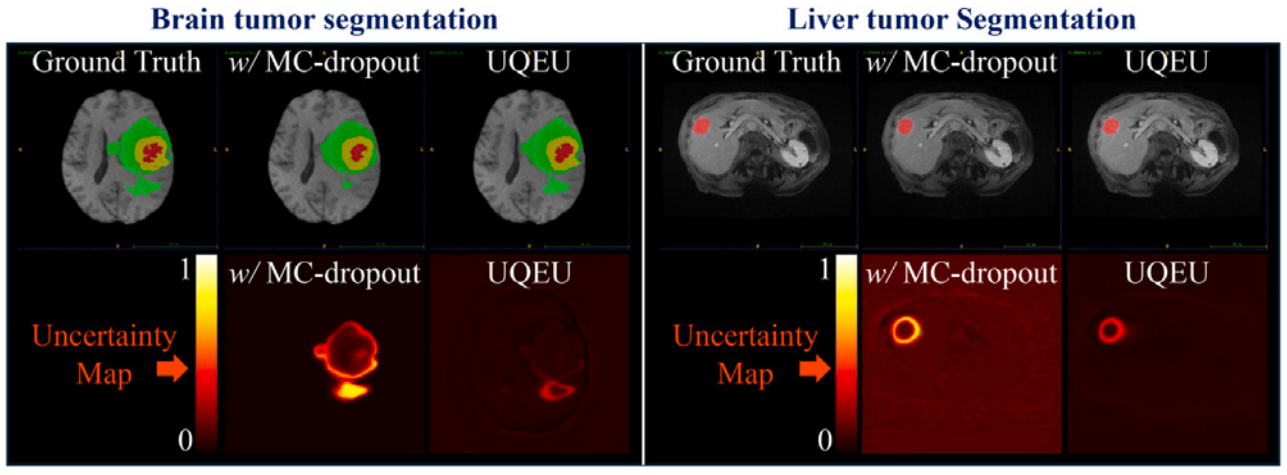

**Fig. 9.** Segmentation results with uncertainty estimation were obtained by using the compared method of MC-dropout and our UQUE. Our UQEU outperforms MC-dropout for tumor segmentation and uncertainty estimation.

*Quantitative results:.* The quantitative evaluation, is shown in Tables 4 and 5, demonstrates that UQEU consistently outperforms MC-dropout in both segmentation accuracy (DSC) and boundary delineation (HD95). For brain MRI segmentation, UQEU achieves higher DSC values across TC, WT, and ET regions, surpassing MC-dropout by 1.7% (TC), 1.5% (WT), and 1.3% (ET) on average. Similarly, in liver tumor segmentation, UQEU improves average DSC by 1.5%, and in kidney tumor segmentation, the improvement reaches 2.5%. Regarding HD95, UQEU reduces boundary errors by 1.9 mm on brain MRI, 1.04 mm on liver MRI, and 1.25 mm on kidney CT, demonstrating its robustness in handling tumor boundaries. These results indicated that UQEU outperforms MC-dropout.

*Qualitative results:.* The visualized segmentation results and predicted uncertainty maps are shown in Fig. 9. It is evident that segmentation results yielded by UQEU achieve a higher overlap with the ground truth compared to those produced by MC-Dropout. While both methods generate uncertainty estimations, UQEU provides well-defined high-uncertainty regions that align closely with tumor boundaries, corresponding to areas of segmentation difficulty. Moreover, UQEU is grounded in the reliable theoretical foundation of the Dempster–Shafer theory (Shafer, 1976; Sensoy et al., 2018), which enables direct uncertainty estimation without requiring separate sampling processes as in MC-Dropout. These findings reinforce the justification for employing UQEU as the uncertainty quantification method within the EGTA-KD framework, aligning with the objective of contrast-enhanced knowledge distillation.

### 5.4. Evaluation of context-aware prompt learning and exploration of the robustness on diverse medical text templates

Context-aware prompt learning contributes to non-contrast medical image segmentation by capturing the contextual information in medical text and improves the robustness of medical prompt embedding for diverse medical prompt templates. To verify the contribution of context-aware prompt learning, we removed the context-aware prompt learning in EGTA-KD for ablation study (named *w/o* CAPL). The quantitative results are shown in the third row of Tables 4 and 5. Specifically, the DSC value of $\text{Avg}_{Brain}$ decreased by 1.7%, in which the DSC value of the TC region decreased the most by 2.2%. The average DSC value for $\text{Avg}_{Liver}$ decreased by 1.4%. The DSC value for kidney tumor segmentation decreased by 0.5%. The HD95 values of $\text{Avg}_{Brain}$, $\text{Avg}_{Liver}$, and kidney tumor increased by 0.94 mm, 0.45 mm, and 0.7 mm, respectively.

To further explore the effectiveness of context-aware prompt learning, we evaluated our EGTA-KD and EGTA-KD *w/o* CAPL on three template versions of medical prompt (in Table 1). The performance of this ablation study between our EGTA-KD and EGTA-KD *w/o* CAPL among different prompt templates is shown in Fig. 10. With the help of context-aware prompt learning, all three versions of our EGTA-KD (i.e., EGTA-KD - v1, v2, and v3) outperform the segmentation performance of *w/o* CAPL. Besides, Fig. 10 shows that among three medical template versions of our EGTA-KD, the EGTA-KD on medical template version 1 (EGTA-KD v1) gains the best segmentation performance while EGTA-KD v3 shows lowest performance. It proved that the choice of medical prompt template is also critical. All these experimental results of the ablation study indicated that context-aware prompt learning contributes to medical prompt modeling for tumor segmentation.

### 5.5. Statistical analysis of paired t-test

The results of the statistical analysis using paired t-tests are presented in Table 2, Table 3, Table 4, and Table 5, focusing on DSC and HD95 metrics. For the DSC metrics, Tables 2 and 4 summarize the p-values comparing EGTA-KD against five SoTA methods and among the ablation configurations. All p-values are below 0.05, indicating statistically significant differences in segmentation accuracy across all datasets and tumor segmentation tasks. The ablation studies further confirm that excluding any individual component from EGTA-KD results in statistically significant changes in DSC values.

Similarly, the HD95 metrics are analyzed in Tables 3 and 5. The paired t-tests show that EGTA-KD consistently outperforms the SoTA methods, with all p-values below 0.05, demonstrating statistically significant differences in boundary delineation accuracy. Additionally, ablation study comparisons reveal significant differences in HD95 metrics when specific components of EGTA-KD are removed, as all p-values remain below 0.05. These results highlight the statistical reliability of the differences observed in both DSC and HD95 metrics.

### 5.6. Robustness evaluation

To evaluate the robustness of the proposed EGTA-KD framework, experiments were conducted under realistic distribution shifts using the BraTS2021 dataset. The BraTS2021 dataset includes data from two centers, the University of California San Francisco (UCSF) with 382 subjects and the University of Pennsylvania (UPENN) with 511 subjects. To simulate realistic domain shifts, the evaluation was performed under varying percentages of training data from each center. Three training percentages (5%, 30%, 50%, 70%, and 95%) were used to train the model, while the remaining data served as the test set to evaluate generalization under unseen distribution shifts. This setup simulates real-world scenarios where domain-specific variability is prevalent, allowing a thorough assessment of the robustness of the proposed framework.

The results in Tables 6 and 7 demonstrate that the DSC values for UCSF test data remain consistent, with averages ranging from 0.910 to 0.918, and for UPENN test data, from 0.919 to 0.907 as the percentage of UCSF training data increases from 5% to 95%. Similarly, the HD95 (mm) values show minimal variation, with UCSF test data improving slightly from 6.14 mm to 6.01 mm, and UPENN test data varying from 6.07 mm to 6.15 mm across the same scenarios. Experimental results demonstrate that the EGTA-KD framework maintains remarkable robustness under varying training data distributions, with minimal impact on segmentation performance despite significant shifts in domain-specific data proportions. This stability highlights the framework's reliability (i.e., robustness to distribution shifts) and potential clinical applicability. Additionally, the visualization of uncertainty provides interpretable predictions and confidence estimates, further enhancing its robustness and reliability in clinical scenarios.

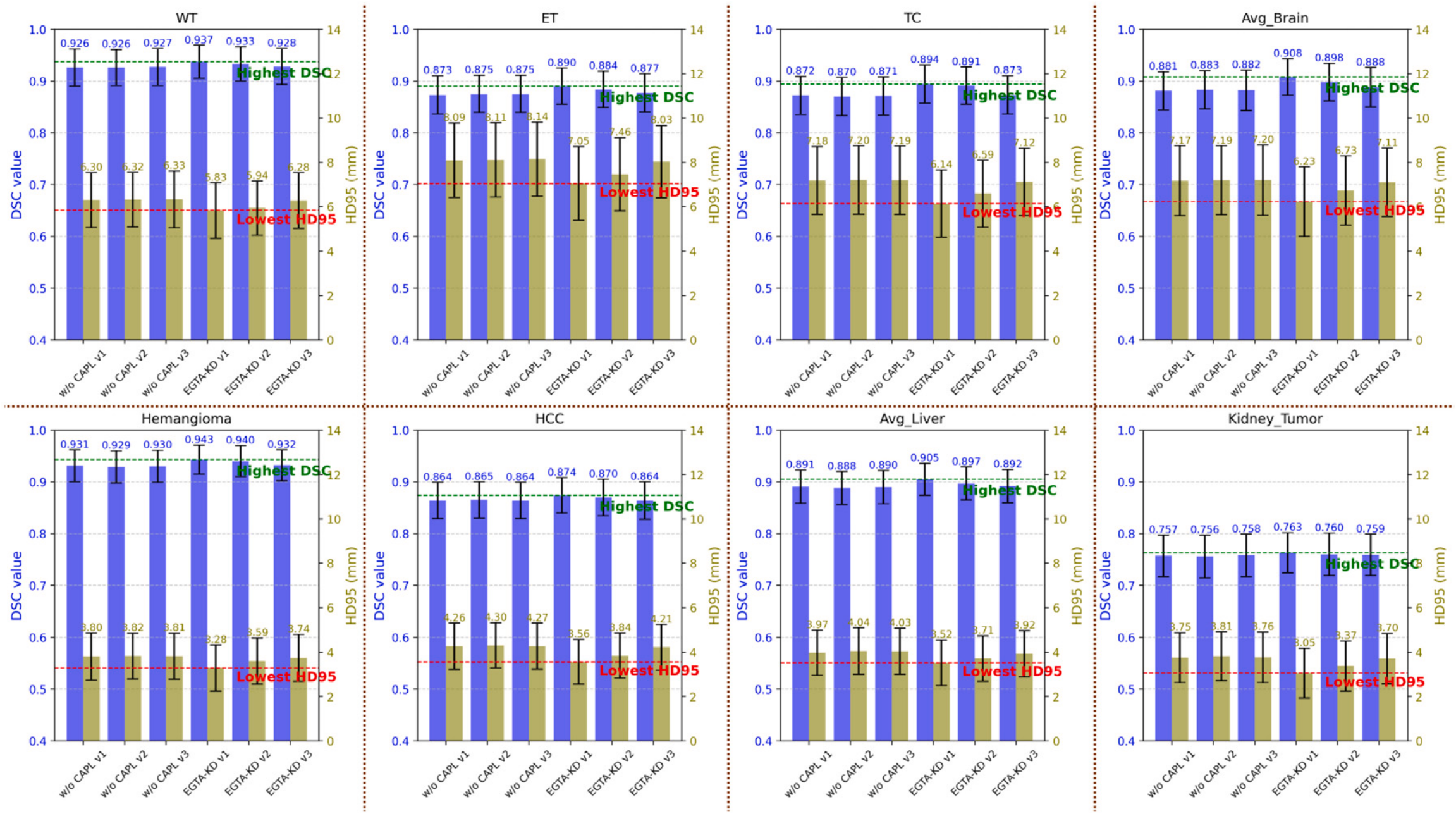

**Fig. 10.** Performance comparison for ablation study of context-aware prompt learning among three different medical prompt templates. This figure presents a comparative analysis of the DSC and HD95 metrics across eight tumor classes. The top row illustrates results for brain MRI tumors (WT, ET, TC, $\text{Avg}_{Brain}$), while the bottom row shows results for liver and kidney tumors (hemangioma, HCC, $\text{Avg}_{Liver}$, kidney tumor). The left $y$-axis (blue) represents DSC values, and the right $y$-axis (olive) represents HD95 values in millimeters. Blue bars (■) indicate DSC values, and olive bars (■) indicate HD95 values, both accompanied by error bars to show standard deviations. Each subplot highlights the highest DSC with a green dashed line (- - -) labeled “Highest DSC” and the lowest HD95 with a red dashed line (- - -) labeled “Lowest HD95”, providing a clear comparison of segmentation performance across different methods.

**Table 6**
DSC metrics for UCSF and UPENN test datasets under varying training data distributions.

| Percentage of training | DSC for UCSF test data | | | | DSC for UPENN test data | | | |
|---|---|---|---|---|---|---|---|---|
| | WT | ET | TC | $\text{Avg}_{Brain}$ | WT | ET | TC | $\text{Avg}_{Brain}$ |
| 5% UCSF & 95% UPENN | 0.937 ± 0.030 | 0.890 ± 0.033 | 0.893 ± 0.035 | 0.910 ± 0.032 | 0.946 ± 0.031 | 0.897 ± 0.031 | 0.904 ± 0.032 | 0.919 ± 0.031 |
| 30% UCSF & 70% UPENN | 0.940 ± 0.031 | 0.893 ± 0.033 | 0.897 ± 0.034 | 0.913 ± 0.031 | 0.943 ± 0.032 | 0.895 ± 0.031 | 0.901 ± 0.033 | 0.916 ± 0.030 |
| 50% UCSF & 50% UPENN | 0.943 ± 0.030 | 0.895 ± 0.031 | 0.898 ± 0.034 | 0.915 ± 0.032 | 0.940 ± 0.032 | 0.892 ± 0.033 | 0.894 ± 0.031 | 0.912 ± 0.032 |
| 70% UCSF & 30% UPENN | 0.945 ± 0.031 | 0.895 ± 0.032 | 0.901 ± 0.032 | 0.916 ± 0.031 | 0.940 ± 0.032 | 0.890 ± 0.031 | 0.892 ± 0.033 | 0.912 ± 0.032 |
| 95% UCSF & 5% UPENN | 0.948 ± 0.031 | 0.897 ± 0.031 | 0.905 ± 0.032 | 0.918 ± 0.030 | 0.936 ± 0.032 | 0.887 ± 0.032 | 0.888 ± 0.033 | 0.907 ± 0.032 |

**Table 7**
HD95 (mm) metrics for UCSF and UPENN test datasets under varying training data distributions.

| Percentage of training | HD95 (mm) for UCSF test data | | | | HD95 (mm) for UPENN test data | | | |
|---|---|---|---|---|---|---|---|---|
| | WT | ET | TC | $\text{Avg}_{Brain}$ | WT | ET | TC | $\text{Avg}_{Brain}$ |
| 5% UCSF & 95% UPENN | 5.59 ± 1.22 | 6.90 ± 1.67 | 6.06 ± 1.46 | 6.14 ± 1.49 | 5.50 ± 1.21 | 6.78 ± 1.62 | 5.98 ± 1.45 | 6.07 ± 1.44 |
| 30% UCSF & 70% UPENN | 5.56 ± 1.22 | 6.87 ± 1.66 | 6.03 ± 1.47 | 6.12 ± 1.48 | 5.53 ± 1.21 | 6.82 ± 1.63 | 6.02 ± 1.49 | 6.10 ± 1.47 |
| 50% UCSF & 50% UPENN | 5.52 ± 1.21 | 6.83 ± 1.64 | 5.96 ± 1.48 | 6.06 ± 1.44 | 5.56 ± 1.22 | 6.85 ± 1.66 | 6.07 ± 1.46 | 6.15 ± 1.42 |
| 70% UCSF & 30% UPENN | 5.50 ± 1.22 | 6.81 ± 1.63 | 5.92 ± 1.47 | 6.04 ± 1.45 | 5.60 ± 1.23 | 6.88 ± 1.62 | 6.11 ± 1.45 | 6.18 ± 1.46 |
| 95% UCSF & 5% UPENN | 5.46 ± 1.22 | 6.78 ± 1.62 | 5.89 ± 1.45 | 6.01 ± 1.44 | 5.62 ± 1.23 | 6.85 ± 1.64 | 6.08 ± 1.46 | 6.15 ± 1.47 |

### *5.7. Discussion of complexity-performance trade-off*

We compared the parameter counts across representative methods to evaluate the trade-off between model complexity and segmentation performance. Vision-only baselines such as nnU-Net (∼25M) and Rg-GAN (∼47M) adopt relatively lightweight architectures but lack the capacity to model cross-modal or semantic knowledge. Methods like KD-Net (∼66M) employ teacher–student distillation yet remain limited to unimodal features. In contrast, CLIP-UniMo (∼96M) and PKL (∼125M) integrate cross-modal or prioritized learning but require significantly larger models during both training and inference. Our EGTA-KD (∼113M during training) incorporates a CLIP text encoder only in the training phase and distills textual knowledge into a lightweight student network (∼25M), achieving a favorable balance between performance and inference efficiency. This design facilitates practical deployment by reducing inference complexity, which is particularly beneficial in resource-constrained clinical scenarios.

Our cross-modal design prioritizes simplicity and efficiency to avoid unnecessary computational burden. Specifically, prompt learning is performed only during the pretraining teacher network stage, where visual and textual features are aligned using pre-computed text embeddings. During inference, the student network operates independently, relying solely on visual features and distilled knowledge, with no text processing or prompt learning involvement. This design eliminates additional inference overhead and ensures a lightweight deployment. Moreover, by employing a prompt-tuning strategy instead of training large-scale language models from scratch, we maintain the semantic advantages of cross-modal learning while significantly reducing computational cost.

## 6. Conclusion

The proposed EGTA-KD provides a novel knowledge distillation framework with evidence modeling and cross-modal learning for non-contrast medical image segmentation. The innovative TACMS introduces tumor score maps for tumor-aware cross-modal learning, achieving pixel-wise text feature embedding while incorporating sufficient spatial information from images. The DLKD distills contrast-enhanced knowledge from the contrast-enhanced to the non-contrast domains by minimizing tumor score map errors and matching evidence distribution. Additionally, the proposed UQEU quantifies the uncertainty of contrast-enhanced features to gather reliable evidence in the tumor region, marking the first time the reliability of contrast-enhanced knowledge has been considered in AI contrast agent generation. Furthermore, context-aware prompt learning captures contextual information in diverse medical prompts, enhancing the extraction and robustness of medical prompt features. Ablation studies indicated that each component in our EGTA-KD contributes to tumor segmentation on non-contrast medical images. Extensive experimental results demonstrated that our proposed EGTA-KD outperforms the compared state-of-the-art methods in non-contrast medical image segmentation. Therefore, EGTA-KD provides a reliable tool for contrast-enhanced knowledge distillation, having great potential to provide a contrast agent-free method with safe, time-saving, and cost-effective advantages for tumor segmentation.

## CRediT authorship contribution statement

**Jianfeng Zhao:** Conceptualization, Methodology, Software, Validation, Writing – original draft, Writing – review & editing. **Shuo Li:** Writing – review & editing, Resources, Conceptualization.

## Declaration of competing interest

The authors declare that they have no known competing financial interests or personal relationships that could have appeared to influence the work reported in this paper.

## Data availability

The authors do not have permission to share data.